\documentclass[onecolumn]{aastex701}

\usepackage{amsmath}
\usepackage{amssymb}
\usepackage{hyperref}

\newcommand\iroman{{\it Roman }}
\newcommand\iromann{{\it Roman}}
\newcommand\synthpop{{\tt SynthPop }}
\newcommand\synthpopp{{\tt SynthPop}}

\defcitealias{synthpopI}{J. Kl{\"u}ter \& M. J. Huston et al.}
\defcitealias{Terry2026}{T26}
\defcitealias{Penny2019}{P19}
\defcitealias{paperI}{Paper I}
\defcitealias{rotac_report}{ROTAC}
\defcitealias{rdox2022}{Roman User Documentation, 2022-}

\newcommand\lsu{\affiliation{Department of Physics \& Astronomy, Louisiana State University, Baton Rouge, LA 70803, USA}}
\newcommand\lsucct{\affiliation{Center for Computation \& Technology, Louisiana State University, Baton Rouge, LA 70803, USA}}
\newcommand\osu{\affiliation{Department of Astronomy, The Ohio State University, Columbus, OH 43210, USA}}
\newcommand\berkeley{\affiliation{Department of Astronomy, University of California Berkeley, Berkeley, CA 94720, USA}}
\newcommand\umd{\affiliation{Department of Astronomy, University of Maryland, College Park, MD 20742, USA}}
\newcommand\goddard{\affiliation{Code 667, NASA Goddard Space Flight Center, Greenbelt, MD 20771, USA}}

\newcommand\osaka{\affiliation{Department of Earth and Space Science, Graduate School of Science, Osaka University, Osaka, 560-0043, Japan}}

\newcommand\ipac{\affiliation{IPAC, Caltech, 1200 E. California Blvd., Pasadena, CA 91125, USA}}

\newcommand\salerno{\affiliation{Dipartimento di Fisica ``E.R. Caianiello'', Università di Salerno, Via Giovanni Paolo 132, Fisciano, I-84084, Italy}}

\shorttitle{Roman's Galactic Context with SynthPop}
\shortauthors{Huston et al.}
\graphicspath{{./}{figures/}}

\begin{document}

\title{An Updated SynthPop Model for Microlensing Simulations II: Predictions and Implications for the Roman Galactic Bulge Time Domain Survey}


\author[0000-0003-4591-3201]{Mace J. Huston}
\berkeley 
\email[show]{mhuston@berkeley.edu}

\author[0000-0003-4310-3440]{Alison L. Crisp}
\osu
\email{crisp.92@osu.edu}

\author[0000-0001-7506-5640]{Matthew T. Penny}
\lsu
\lsucct
\email{penny1@lsu.edu}

\author[0000-0002-5029-3257]{Sean K. Terry}
\umd
\email{skterry@umd.edu}

\author[0009-0002-1973-5229]{Marz Newman}
\lsu
\email{mnewm25@lsu.edu}

\author[0009-0009-1267-8445]{Riley Patlak}
\berkeley
\email{rileypatlak@berkeley.edu}



\collaboration{20}{(Leading Authors)}

\author[0000-0002-0287-3783]{Natasha S. Abrams}
\berkeley
\email{nsabrams@berkeley.edu}





\author[0000-0001-8043-8413]{David P. Bennett}
\umd
\email{bennett.moa@gmail.com}

\author[]{Aparna Bhattacharya}
\umd
\email{abhatta5@umd.edu}

\author[0000-0001-9879-9313]{Tabetha S. Boyajian}
\lsu
\email{boyajian@lsu.edu}

\author[0000-0003-4590-0136]{Valerio Bozza}
\salerno
\affiliation{Istituto Nazionale di Fisica Nucleare, Sezione di Napoli, Via Cintia, 80126, Napoli, Italy}
\email{valboz@sa.infn.it}






\author[0000-0003-0395-9869]{B. Scott Gaudi}
\osu
\email{gaudi.1@osu.edu}

\author[orcid=0009-0007-3944-7298]{Jon Hulberg}
\affiliation{NASA Postdoctoral Program Fellow, NASA Goddard Space Flight Center, 8800 Greenbelt Rd, Greenbelt, MD 20771, USA}
\email{jonhulbergwork@protonmail.com}


\author[0000-0003-2267-1246]{Stela Ishitani Silva}
\ipac 
\goddard
\email{stela.ishitani@gmail.com}




\author[0000-0002-6406-1924]{Casey Y. Lam}
\ipac
\email{clam@carnegiescience.edu}

\author[0000-0001-9611-0009]{Jessica R. Lu}
\berkeley
\email{jlu.astro@berkeley.edu}

\author[0000-0001-5924-8885]{Amber Malpas}
\osu
\email{malpas.1@osu.edu}

\author[0009-0004-1245-092X]{Arjun Murlidhar}
\osu
\email{murlidhar.4@osu.edu}

\author[0000-0002-7669-1069]{Sebastiano Calchi Novati}
\ipac
\email{snovati@ipac.caltech.edu}

\author[0000-0001-8472-2219]{Greg Olmschenk}
\goddard \umd
\email{greg@olmschenk.com}


\author[0000-0002-3481-9052]{Keivan G.\ Stassun}
\affiliation{Department of Physics and Astronomy, University of Georgia, Athens, GA 30602, USA}
\email{keivan.stassun@vanderbilt.edu}



\author[0000-0002-4035-5012]{Takahiro Sumi}
\osaka
\email{sumi@ess.sci.osaka-u.ac.jp}

\author[0000-0002-3612-5628]{Emelly D. Tiburcio}
\lsu
\email{etibur1@lsu.edu}

\author[0000-0002-9881-4760]{Aikaterini Vandorou}
\affiliation{Sorbonne Universit\'e, CNRS, Institut d'Astrophysique de Paris, IAP, F-75014, Paris, Franc}
\email{katievan@umd.edu}



\author[0000-0003-2872-9883]{Farzaneh Zohrabi}
\lsu
\email{fzohra2@lsu.edu}

\collaboration{51}{(Roman Galactic Exoplanet Survey Project Infrastructure Team)}

\begin{abstract}

The {\it Nancy Grace Roman Space Telescope}'s upcoming Galactic Bulge Time Domain Survey (RGBTDS) is expected to detect $>$1,000 new exoplanets and possibly hundreds of black holes and neutron stars throughout the Milky Way via gravitational microlensing. 
This deep, high-resolution infrared survey will probe different parts of the Galaxy than the long-running, optical microlensing surveys from the ground.
In Paper I, we presented an updated Galactic model implementation via {\tt SynthPop}, optimized for optical and infrared survey simulation toward the Galactic bulge. 
Here, we provide estimates of microlensing event rates and total yields for the RGBTDS. 
We predict a total of $\sim$88,000 detectable microlensing events assuming only stars and remnants as lenses, and only single-source, single-lens events. 
This yield estimate is higher than that of some prior simulations (60\% more events than M. T. Penny et al. 2019) due to changes in the survey fields and the underlying Galactic model, as well as their methodology of scaling yields to match observed event rates from optical surveys.
Our simulations provide reasonable priors on microlensing parameters such as source distance for individual event analyses.
Still, significant uncertainties exist in the structure of the inner Galaxy, and measuring infrared star counts and event rates in and below the Galactic plane with Roman will enable further refinement of our models.

\end{abstract}


\section{Introduction} \label{sec:intro}

The \textit{Nancy Grace Roman Space Telescope} will begin its Galactic Bulge Time Domain Survey (GBTDS) in February 2027 with primary requirements to discover large numbers of cold and free-floating planets via microlensing, and to measure the masses of a significant fraction of the bound planets~\citep{Spergel2015, Penny2019, Johnson2020, Terry2026-mass}. Interpreting the planet demographic results of the survey will require detailed understanding of the Galaxy along the line of sight from Earth through the bulge and into the far disk. In particular, {\it Roman}'s will only directly measure masses and distances for ${\sim}40$~percent of its microlensing planets~\citep{Terry2026-mass}, with the rest only having statistical mass constraints from Galactic models. Even for planetary microlensing events that do have microlensing observables that enable mass measurements, comparison with the expectations of Galactic models is important for establishing the plausibility of the model when the mass and distance sensitive observables are subject to systematic errors~\citep[e.g.,][]{Penny2016}. With the GBTDS about to start the time is opportune to review the expected properties of Roman's microlensing events, including where the sources and lenses lie in the Galaxy, and how Roman's capabilities may adjust intuition built from decades of experience with ground-based microlensing surveys.

Roman launched in August 2026 and will begin its Galactic Bulge Time Domain Survey (GBTDS) in February 2027. The GBTDS will perform deep near-infrared imaging at a fast cadence across 1.4 square degrees of the Southern Galactic Bulge (centered at $l=0.5^\circ$, $b=-1.4^\circ$) and a 0.28 square degree region on the Galactic Center (centered at $l=0.0^\circ$, $b=-0.2^\circ$). The Galactic bulge is observable by Roman for two 72-day season per year, centered on the Spring and Fall equinoxes. Throughout \iromann's nominal 5-year mission, the GBTDS will perform 3 high-cadence observing seasons at the beginning, 4 low-cadence seasons in the middle, and 3 additional high-cadence seasons at the end. During its high-cadence seasons, \iroman will take images in the primary wide filter F146 (a wide band from 0.93-2.00 $\mu$m) at a 12.1-minute cadence, accompanied by lower-cadence ($\sim$12 hour) observations in F087 (0.76-0.98 $\mu$m) and F213 (1.95-2.30$\mu$m)\footnote{Bandpass data from the \href{https://github.com/RomanSpaceTelescope/roman-technical-information/tree/v1.2}{Roman Space Telescope Technical Information Repository v1.2}}. During the low-cadence seasons, gap-filling GBTDS observations will be performed at a $\sim$3-5 day cadence. At the start, middle, and end of all 10 of these seasons, snapshot photometry will be taken in \iromann's remaining 5 filters as well as GRISM spectroscopy. See the Roman Observations Time Allocation Committee report (\citetalias{rotac_report}, \citeyear{rotac_report}).

\subsection{Microlensing Introduction}
While the GBTDS has a wide range of science goals (\citetalias{rotac_report}, \citeyear{rotac_report}), the survey has top level science requirements to find and characterize large numbers of cold and free-floating planets via microlensing.
Gravitational microlensing occurs when a massive ``lens'' object passes in close alignment in front of a luminous ``source'' object, bending its light. This causes a transient photometric brightening and astrometric displacement of the source. The scale of a microlensing event is set by the angular Einstein ring radius, which is:
\begin{equation}
    \theta_{\rm E} = \sqrt{\kappa M_l \pi_{\rm rel}},
\end{equation}
where the constant $\kappa = 4G/c^2 {\rm AU} \simeq 8.144\  {\rm mas}\ M_\odot^{-1}$, $M_l$ is the lens mass \citep{Gould2000}. The relative parallax is $\pi_{\rm rel} = \pi_{\rm l} - \pi_{\rm s}$, where $\pi_{\rm l}$ and $\pi_{\rm s}$ are the lens and source parallaxes, respectively. The timescale of the event proportional to the Einstein ring radius crossing time $t_E = \theta_E/\mu_{rel}$, where $\mu_{rel}$ is the lens-source relative proper motion. In some cases, particularly for long-timescale events or those observed simultaneously from ground and space, distortions in the light curve due to changing viewing angle may be measurable and quantified as $\pi_E = \pi_{\rm rel}/\theta_E$. Another key parameter, $u_0$, is the minimum separation between the lens and source normalized by $\theta_E$, which determines the maximum photometric amplification. 

For an individual microlensing event, a lens mass cannot necessarily be determined from the photometric signal alone. Einstein timescale $t_E$ is a degenerate function of the lens mass, distance to the lens and source, and the relative proper motion between the lens and source. 
This degeneracy may be broken via astrometric microlensing, lens flux detection, microlensing parallax, finite source effects, and/or by applying a Galactic model. Astrometric microlensing enabled the confirmation of the first isolated stellar mass black hole, OGLE-2011-BLG-0462 \citep{Lam2023,Sahu2025}. 
The GBTDS will provide high-precision astrometric data for all events \citep[see e.g.][]{McKinnon2026}, enabling the detection of black holes on a much larger, more systematic scale than previously possible \citep[see e.g.][]{Lam2023wp}. 

In addition to individual lens system characterization, microlensing surveys toward the Galactic bulge can provide valuable probes of the bulk stellar and compact remnant populations of the Milky Way. Microlensing event rates and distributions can inform studies of the stellar initial mass function \citep[e.g.][]{Wegg2017,Chabrier2023} and Galactic structure and kinematics \citep[e.g.][]{Koshimoto2021model}. 

\subsection{Prior Roman Microlensing Simulations}
Significant simulation efforts have been undertaken to optimize and prepare for the GBTDS. 
\citet[][hereafter \citetalias{Penny2019}]{Penny2019} estimated yields for the WFIRST\footnote{Wide-Field Infrared Survey Telescope, the former name of the Nancy Grace Roman Space Telescope.} Cycle 7 and prior mission designs, estimating a yield of $\sim$27,000 total microlensing events with $|u_0|<1$ and 54,000 with $|u_0|<3$, with $\sim$1,400 bound planet detections. This simulation used the Besan{\c c}on Galactic model version 1106 (BGM1106; an intermediate version between those presented by \citealp{Robin2012b} and \citealp{Robin2014}; see \citealp{Penny2013}), with scaling factors incorporated to better reproduce observed star counts and microlensing event rates per source star. 
For the same survey design and underlying Galactic model,
\citet{Johnson2020} predicted an additional yield of $\sim$250 free-floating planets (FFPs), and
\citet{Lastovka2025} predicted an order of 1 detectable exomoon event.

The Cycle 7 survey design consisted of 7 fields in the lower Galactic bulge (primarily at $b=1.64^\circ)$ with placement optimized for maximal star counts while avoiding the very high extinction in the Galactic plane. The final GBTDS survey plan covers less total area (6 total fields, 5 contiguous in the lower bulge) but adopts a faster cadence at about 12 minutes instead of 15. Thus, we should expect somewhat reduced yields in the GBTDS for stellar events but increased yields per unit area for very short timescale events those due to planetary systems, moons, or single-lens FFP events. Stellar events typically have high enough signal-to-noise ratios at either cadence that number of stars monitored (determined by survey area) is the dominant factor. Low mass planetary events tend to have lower signal-to-noise, and thus their yields can be increased with a faster cadence that captures more signal. The \citetalias{rotac_report} estimated a yield change of $\sim$10\% fewer $\gtrsim10M_\oplus$ planets and $\sim$5\% more $\lesssim M_{\rm Mars}$ planets for the 12.1 minute cadence with 5 contiguous fields when compared to the an alternative survey plan with a 14.8 minute cadence and 6 contiguous fields. They also noted that a faster cadence improves performance for other science cases, including small transiting planets and asteroseismology.

In \citet[][hereafter \citetalias{paperI}]{paperI}, we presented an updated Galactic model implemented in {\tt SynthPop} (\citetalias{synthpopI}, \citeyear{synthpopI}), which we abbreviate as SP-H25. The next set of planetary simulations for the GBTDS adopted the final pre-launch survey plan discussed in this work and used the SP-H24 Galactic model, a preliminary model version described in \citetalias{paperI}.
The SP-H24 model version was used to optimize the GBTDS field placement in the ROTAC report \citep{rotac_report}.
\citet{Terry2026-mass} used these simulations to demonstrate that the updated GBTDS survey plan can satisfy the mission requirement that distances and masses of $\geq$40\% of host stars be measured to 20\% precision or better. 
From the same underlying simulation, \citet{Saggese2026} predicted 58 multi-planet event yields from the full GBTDS for triple lens events, assuming that all high magnification star-planet binary lens systems host an additional planet.

Beyond exoplanets, other simulation efforts have explored the sensitivity of the GBTDS to stellar remnant and primordial compact objects.
{\tt PopSyCLE} (Population Synthesis for Compact Object Lensing Events; \citealp{Lam2020,Rose2022,Abrams2025}) includes flexible models for compact object population synthesis and stellar companions, which are injected into a Galactic model catalog, propagating stellar motions across the sky to find microlensing events. A suite of GBTDS simulations have been performed with various modifications to this framework.
\citet{Lam2020} initially predicted $\sim$100--1000 black hole (BH) mass measurements.
\citet{Rose2022} showed that different initial-final mass relations and natal kicks may produce significant variations in the statistical yields of BHs, while \citet{Abrams2025} showed that the addition of binary systems do not significantly change BH candidate selection criteria. 
\citet{Pruett2024} and \citet{Fardeen2024} explored the detectability of primordial black holes (PBHs) via Roman, finding that the GBTDS can put constraints on PBH dark matter fractions down to $\sim10^{-1}-10^{-3}$ for $10^{-1}-10^2 M_\odot$ PBH lenses.
\citet{Kaczmarek2026} showed that the GBTDS can also constrain the distribution neutron star natal kicks, which form a distinct spur in $t_E$-$\theta_E$ space for $\gtrsim 300$ km/s kicks.
{\tt PopSyCLE} simulations thus far have relied on variants of the Besan{\c c}on model \citep{Robin2003} implemented in {\tt Galaxia} \citep{Sharma2011} for the underlying Galactic stellar populations. 

In an independent analysis of expected stellar mass BH yields with Roman, \citet{Sajadian2023} estimated that 22-24 BH events would result in $\leq$10\% precision mass measurements after scaling their detection efficiencies to the total $|u_0|<1$ event yield from \citetalias{Penny2019}, assuming the Cycle 7 survey plan plus 10-day cadence gap-filling seasons. The strict mass precision requirement is a factor in why these yields are so much lower than those from {\tt PopSyCLE}, and differences in the underlying Galactic model and BH physics assumptions likely contribute as well.

\subsection{This Work}
All Galactic model simulations in this work used the SP-H25 model version \citepalias{paperI}, generating catalogs via {\tt SynthPop}\footnote{\url{https://github.com/synthpop-galaxy/synthpop}} v1.1.3 \citep{huston_2026_20334473}.
In this work, we discuss the characteristics of \iroman-detectable events in their Galactic context, and provide updated yield estimates for stellar microlensing events in the GBTDS. 

In \S\ref{sec:ext}, we discuss a correction to the extinction values that accounts for the color dependence of extinction on wide-band photometry. We present the model's underlying event rates and distributions across the Galactic bulge in \S\ref{sec:maps}. In \S\ref{sec:galcontext} we present a Roman GBTDS microlensing simulation for stellar and remnant single lens, single source events. We compare our total yield estimate with that of \citet{Penny2019}, discussing Galactic model uncertainties, in \S\ref{sec:discussion} and conclude in \S\ref{sec:concl}. Additionally, following the preparation of \citetalias{paperI}, a new stellar catalog from deep, optical HST imaging across the GBTDS lower bulge fields. We examine the model against this data in \S\ref{sec:hst}, though without completeness corrections, our analysis is limited.

\section{Model Update: Extinction Correction}\label{sec:ext}

In \citetalias{paperI}, we noted that one weakness of {\tt SynthPop} is that extinction in each filter is scaled linearly from $A_{Ks}$ by evaluating the extinction law at a single adopted wavelength for each filter, the Vega flux-scaled effective wavelength. However, the impact of extinction on an individual star depends on the distribution of its flux across the filter, where intrinsically red stars are less affected than blue stars, and increasing extinction has a diminishing impact. This issue is explored in more detail by M. J. Huston et al. (in prep.). Here, we adopt a preliminary version of their correction for extinction in the Roman filters, as the impact is particularly strong for the wide F146 filter, especially in very high extinction regions like the GC field (where $A_{Ks}>2$). In short, we generated a grid of synthetic stellar spectra, applied varying levels of extinction, and computed synthetic photometry via {\tt SPISEA} \citep[Stellar Populations Interface for Stellar Evolution and Atmospheres;][]{Hosek2020}. From this grid, we fit the true extinction in a given filter to a polynomial function depending on $A_{Ks}$ and absolute stellar colors in \iroman filters.

\section{Underlying Microlensing Statistics for \iromann} \label{sec:maps}

We generated two sets of {\tt SynthPop} catalogs\footnote{Catalogs are available via the {\tt SynthPop} Zenodo Community \citep{zenodo_catalogs}.} across the $|l|<4^\circ$, $|b|<4^\circ$ region with 0.1$^\circ$ grid spacing. The ``source'' catalogs include stars with F146$_{\rm AB}<25$, and the ``lens'' catalogs have no magnitude limit. We use AB magnitudes for all simulated \iroman photometry.

\begin{figure}
    \centering
    \includegraphics[width=0.49\linewidth, trim={0 1.5cm 0 1.5cm},clip]{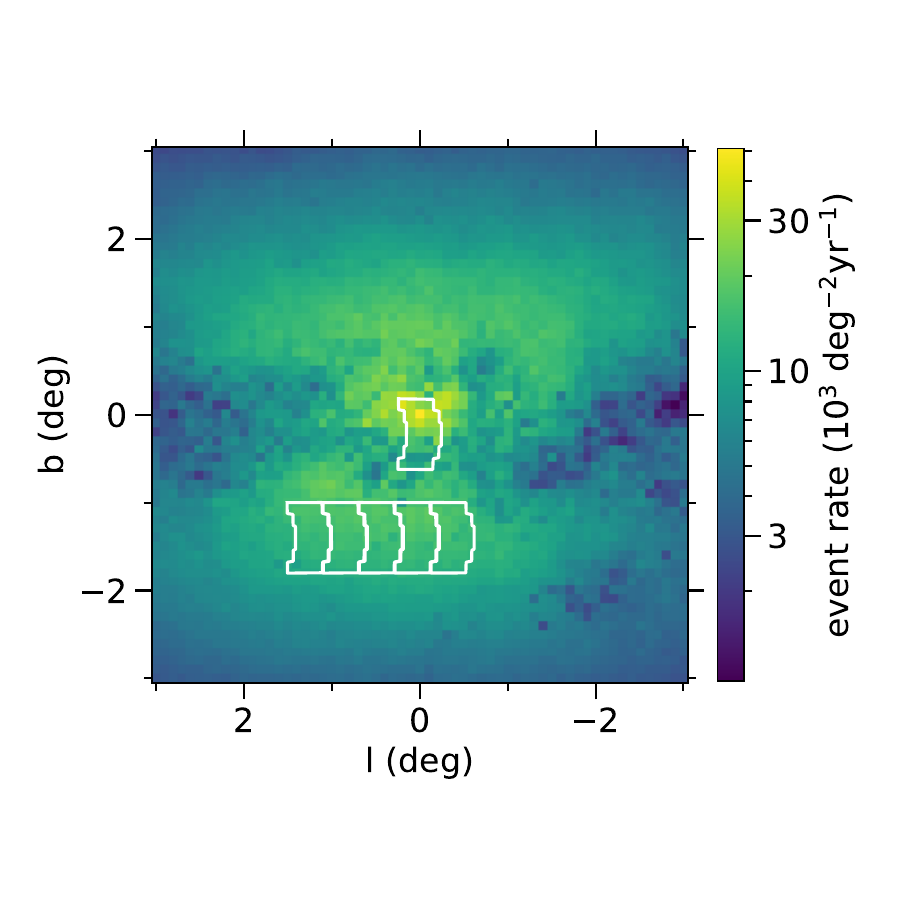}
    \includegraphics[width=0.49\linewidth, trim={0 1.5cm 0 1.5cm},clip]{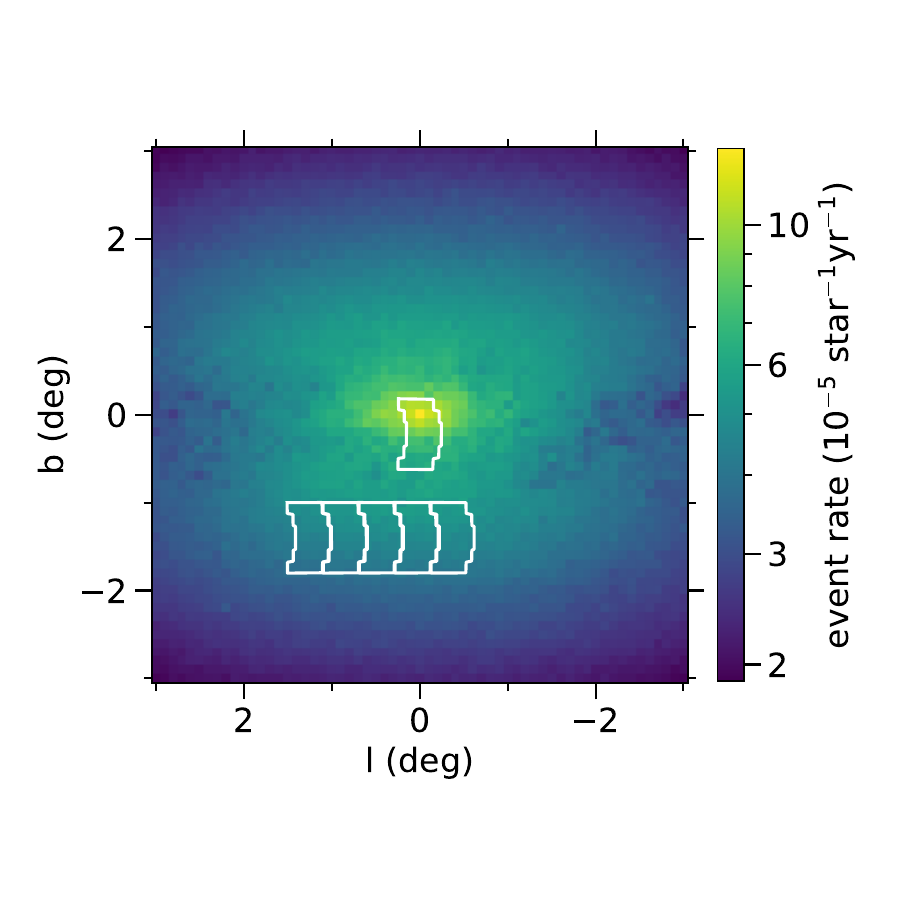}
    \includegraphics[width=0.49\linewidth, trim={0 1.5cm 0 1.5cm},clip]{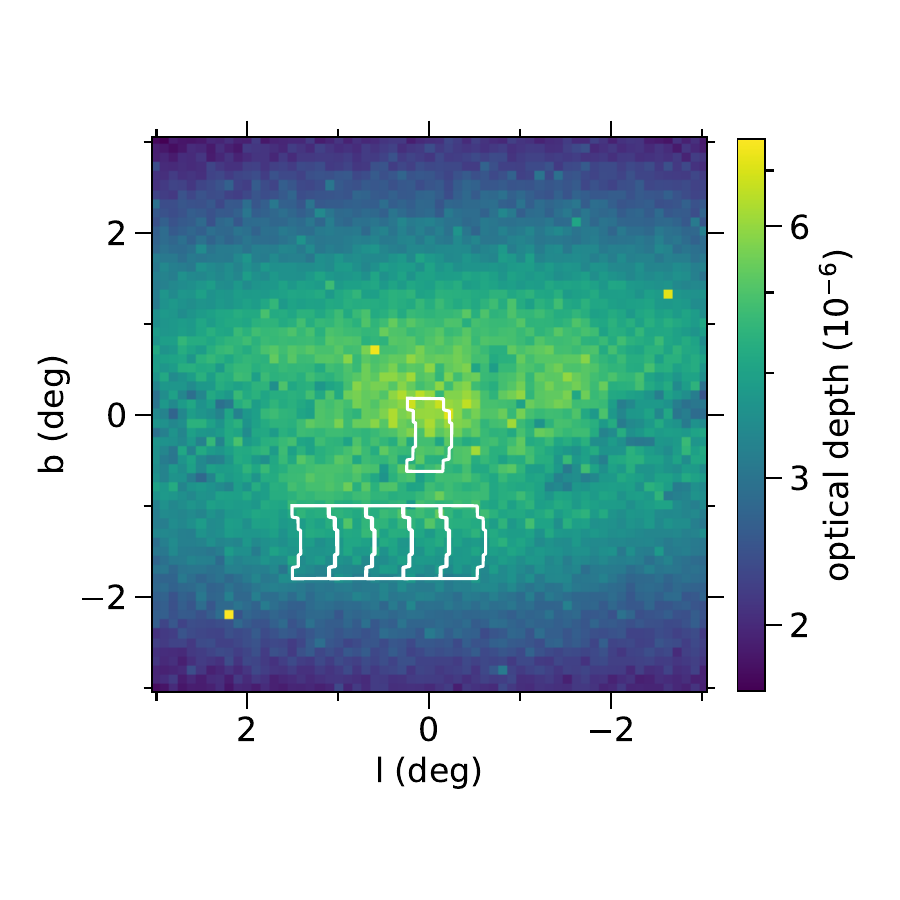}
    \includegraphics[width=0.49\linewidth, trim={0 1.5cm 0 1.5cm},clip]{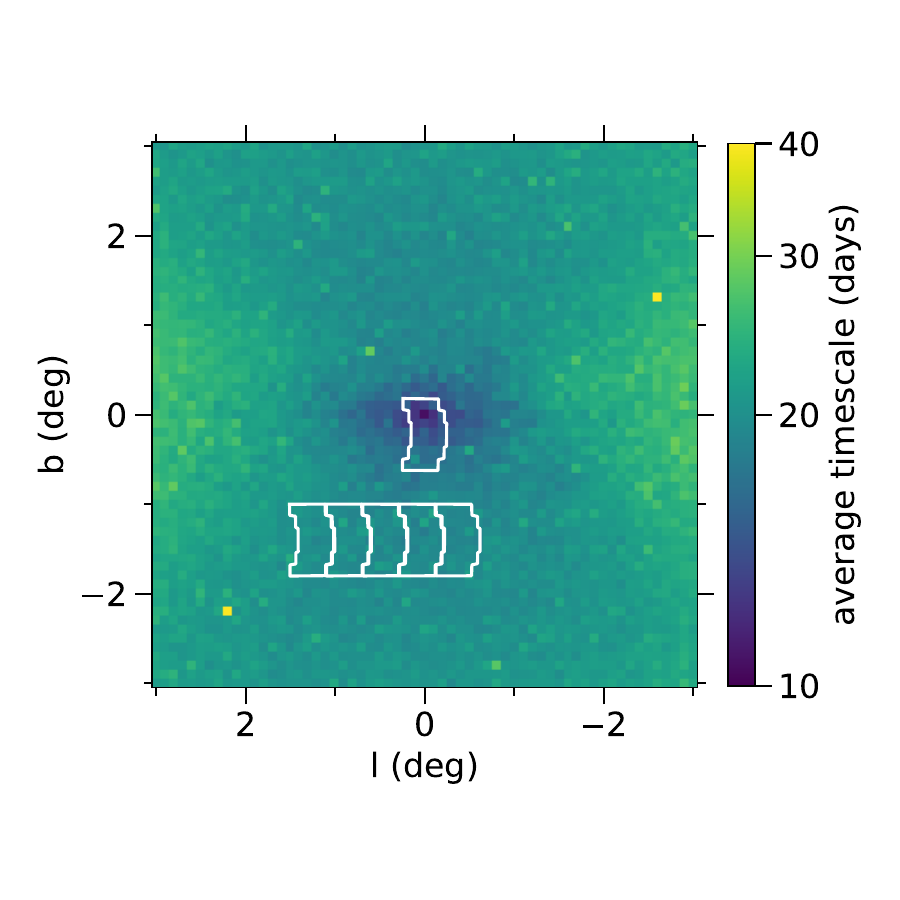}
    \caption{Maps of underlying microlensing event rate per unit area (upper left), event rate per source star (upper right), optical depth (lower left), and average timescale (lower right) for microlensing events with F146$_{\rm src}<$25. These are the underlying event characteristics before accounting for detection efficiency via {\tt gulls}. The RGBTDS Spring fields are outlined in white.}
    \label{fig:roman_rates}
\end{figure}

Figure \ref{fig:roman_rates} presents maps of key microlensing statistics across the inner bulge region ($|l| \leq 4^\circ$, $|b| \leq 4^\circ$), calculated via the Monte Carlo integration formulations presented in \citetalias{paperI}. Microlensing event rates quantify the expected rate of microlensing events in a particular sight-line averaged over a solid angle on the sky, quantified either by events per unit solid angle or events per source star. We also examine the average timescale of microlensing events in a patch of sky and microlensing optical depth, which is the average fraction of source stars that are being lensed at an instant in time. We calculate these rates for events within an Einstein radius ($u_0\leq1$), though the resulting rates may be scaled by $x$ to apply a different $u_0 \leq x$ threshold, as event cross sections scale with $\theta_E\mu_{\rm rel}$. Optical depth must be scaled by $x^2$ for a threshold change because instantaneous Einstein ring coverage scales with $\theta_E^2$. Our source star catalog cut enforces a source magnitude limit of F146$_{\rm AB}<25$ for the events included in these statistics. Finally, we apply timescale limits of 1 hour $\leq t_E \leq$ 5 years for events that Roman can realistically detect. These timescale limits exclude very few events in a star + remnant-only simulation, as only substellar mass objects tend to produce very short events, and muti-year events are very rare with extremely small relative proper motions (see e.g. Figure \ref{fig:lenstype}).

As discussed in \citetalias{paperI}, optical microlensing surveys show a steep dip in event rates within $\sim1^\circ$ of the Galactic plane due to extinction \citep[e.g. OGLE, MOA;][]{Mroz2019,Nunota2025}, while K-band rates peak in the plane \citep[][]{Navarro2020,Wen2023}. The \iroman GBTDS' primary filter F146 is a wide band that covers the standard J- and H- filter wavelength ranges, a shorter infrared wavelength than K-band. 

In our event rate per unit area, we still see some lower rate regions in the Galactic plane due to dust, but the dip is much weaker that those seen in the optical, where rates go to nearly zero. For both event rate values and optical depth, we actually see the event rate peak in the Galactic center, where the very high stellar density of the combined bulge plus nuclear stellar disk creates a strong enough increase in star counts that the rate spikes, despite the higher extinction. Microlensing timescales across the bulge tend to be $\sim20$ days with shorter events being more common toward the Galactic Center (GC), where the relative parallax tends to be smaller due as the majority of lens and source stars as tightly packed in distance, resulting in smaller Einstein radii. The lower contiguous bulge fields for the RGBTDS are well-placed to capture high microlensing event rate per unit area, while avoiding the worst of the extinction which would often prevent detection in the bluer F087 filter. The GC field covers a region where Galactic models including SP-H25 often fail to capture the complex stellar populations, and thus will provide valuable new constraints to improve our models of the Galaxy in the future.



\section{\iroman Microlensing Event Projections} \label{sec:galcontext}

Focusing in on the intended RGBTDS fields (\citetalias{rotac_report}, \citeyear{rotac_report}), we explore the Galactic distribution of microlensing event lenses and sources that the survey is expected to observe. We use the updated RGBTDS layout presented in Table \ref{tab:gbtds_fields}, where the field centers change by season in order to maximize overlap when the detector position angle is rotated \citepalias{rdox2022}. Precise detector regions are computed using the pySIAF package v0.28.0 \citep{pysiaf} with a position angle of 90.6$^\circ$ for Spring (270.6$^\circ$ would be appropriate for Fall). We limit the analysis in this work to the Spring field configuration, ignoring seasonal changes in coverage. 

\begin{deluxetable}{cc|cc}
\tabletypesize{\small}
\tablewidth{0pt}
\tablecaption{Roman Galactic Bulge Time Domain Survey field coordinates, which vary between Spring and Fall seasons as the position angle must be rotated by 180 degrees. We refer to the first 5 fields as the contiguous lower bulge fields and the sixth as the Galactic Center field. \label{tab:gbtds_fields}}
\tablehead{
    \multicolumn{2}{c}{Spring} & \multicolumn{2}{c}{Fall} \\
    \colhead{l ($^{\circ}$)} & \colhead{b ($^{\circ}$)} & \colhead{l ($^{\circ}$)} & \colhead{b ($^{\circ}$)}
}
\startdata
-0.3179 & -1.4000 & -0.4679 & -1.4000 \\
 0.0910 & -1.4000 & -0.0590 & -1.4000 \\
 0.5000 & -1.4000 &  0.3500 & -1.4000 \\
 0.9090 & -1.4000 &  0.7590 & -1.4000 \\
 1.3179 & -1.4000 &  1.1679 & -1.4000 \\
 0.0551 & -0.2213 & -0.0949 & -0.2213 \\
\enddata
\end{deluxetable}

We simulate our microlensing events using {\tt gulls} \citep{Penny2013, Penny2019}\footnote{{\tt gulls} was originally referred to as {\tt MaB$\mu$LS} by \citet{Penny2013}, but has since been separated into a standalone package separate from the Manchester-Besan{\c c}on Microlensing Simulator \citep{Kerins2009,Awiphan2016,Specht2020}.}, a package that creates microlensing events for a given line of sight based on input star catalogs and files defining the desired observing strategy.
{\tt gulls} generates the events by randomly drawing source and lens objects from the input star catalogs, selecting an event time and impact parameter from uniform distributions with limits defined by the user, and calculating the remaining event parameters based on these draws.
Each event is assigned a weight relative to a total event rate for its line of sight, such that summing the weights gives the total number of microlensing events to occur within the survey area and time \citepalias[see ][ for more details]{Penny2019}.

\subsection{Total Yield}\label{sec:yield}

We generate a dense grid of \synthpop star catalogs (0.05$^\circ$ grid spacing) from which to draw source and lens objects.
We provide input files replicating the observing strategy described in the ROTAC Report, with a 12.1 minute cadence in F146 and 12 hour cadence in F087 and F213.
We assume an approximate GBTDS start date of February 12, 2027, with observations occurring in the first three bulge seasons of Roman's 5-year mission, scaling up yields by a factor of 2 to account for the final three bulge seasons. The true yield will be even higher, as additional events will be observed during the slower-cadence middle 4 bulge seasons.
Events were generated with an impact parameter limit of $|u_0|\leq 3$.
For the purpose of this paper, we simulate only events consisting of a single source and single lens.

\begin{figure}
    \centering
    \includegraphics[width=0.7\linewidth]{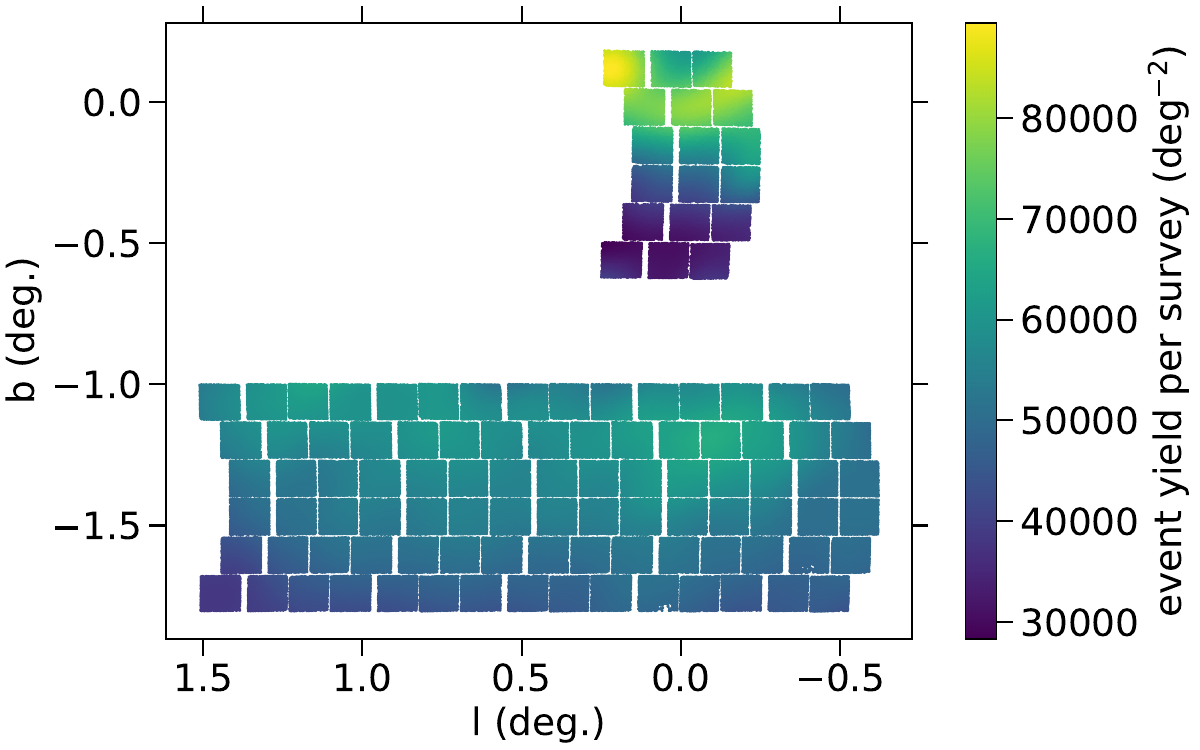}
    \caption{On-sky distribution of {\tt gulls} events within the RGBTDS Spring fields which deviate by $\chi^2 \geq 500$ from a flat light curve. Each square chip covers 0.016 square degrees.}
    \label{fig:gulls_event_coords}
\end{figure}

We select ``detectable'' events as those with $\chi^2>500$ from constant flux for the primary filter light curve. Figure \ref{fig:gulls_event_coords} shows the {\tt gulls} events that met the selection criteria and lie within the Spring GBTDS fields.
The total yield is 87,700 events, with 72,700 in the lower bulge fields and 15,000 in the GC field. Of the total events, 47,300 have $|u_0|\leq1$ (37,800 lower bulge and 9,500 GC). Both event tables are available via Zenodo \citep{huston_2026_25310659}, along with selected histogram data for use as priors in microlensing analysis.

\subsection{Galactic Distribution of Microlensing Events}
The full description of our model is given in \citetalias{paperI}, but we summarize key details relevant to these results here. The disk follows an exponential distribution with properties fit to Gaia kinematics \citep{Koshimoto2021model}. The bulge is a triaxial ellipsoid at an angle of 29.4$^\circ$ from our line of sight toward the Galactic center \citep{Cao2013}. The nuclear stellar disk is an axisymmetric self-consistent equilibrium model combining density and kinematics, which dominates the stellar contents of the inner few hundred parsecs of the Galactic disk \citep{Sormani2022}.

\begin{figure}
    \centering
    \includegraphics[width=0.49\linewidth]{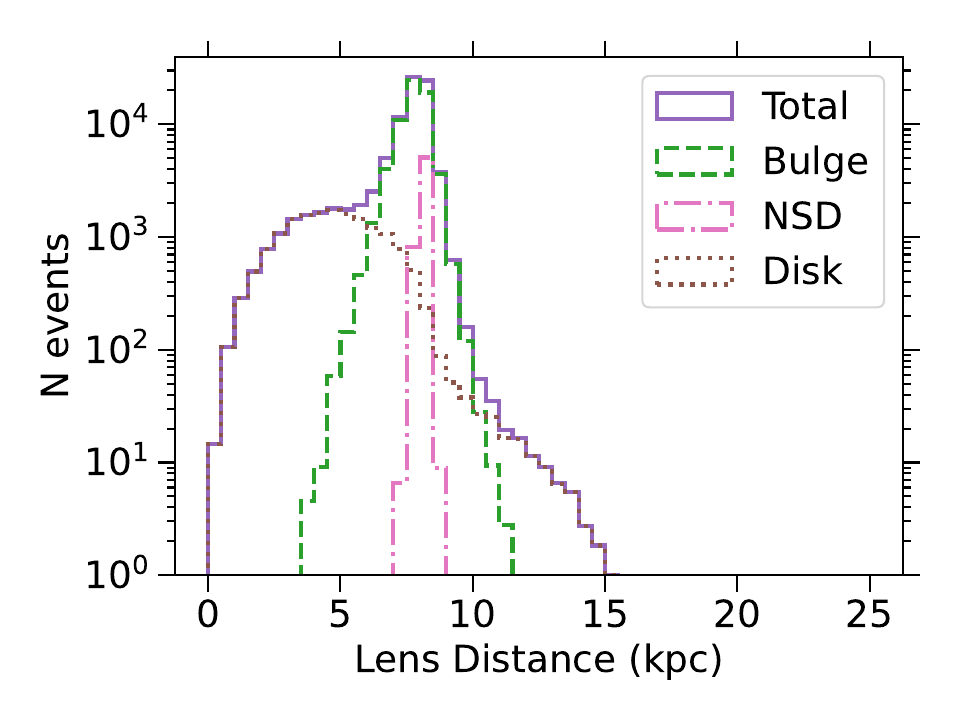}
    \includegraphics[width=0.49\linewidth]{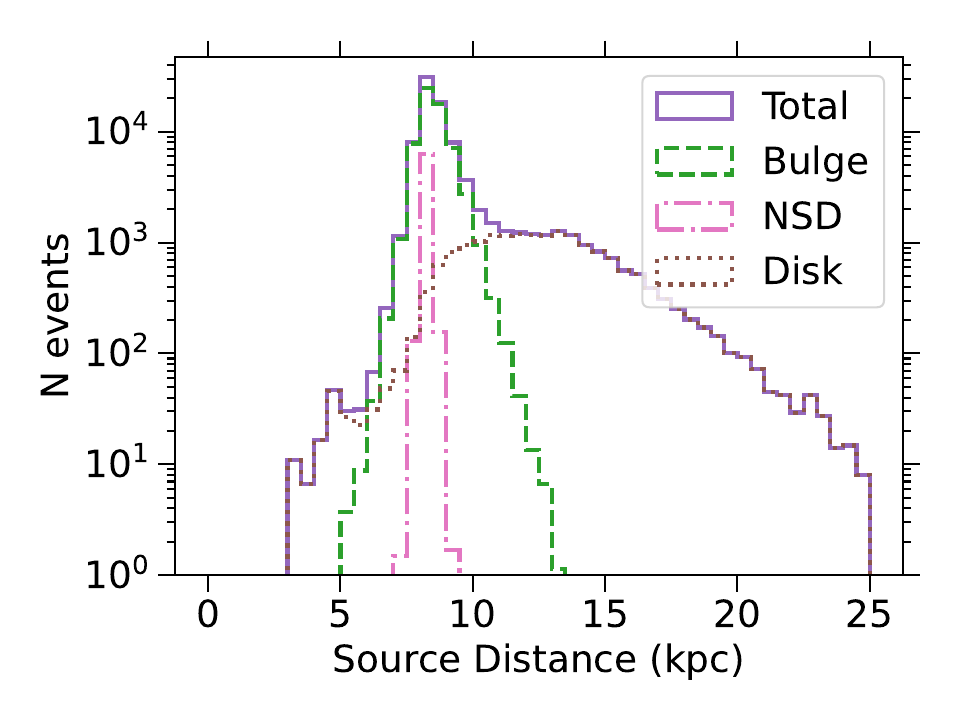}
    \includegraphics[width=0.49\linewidth]{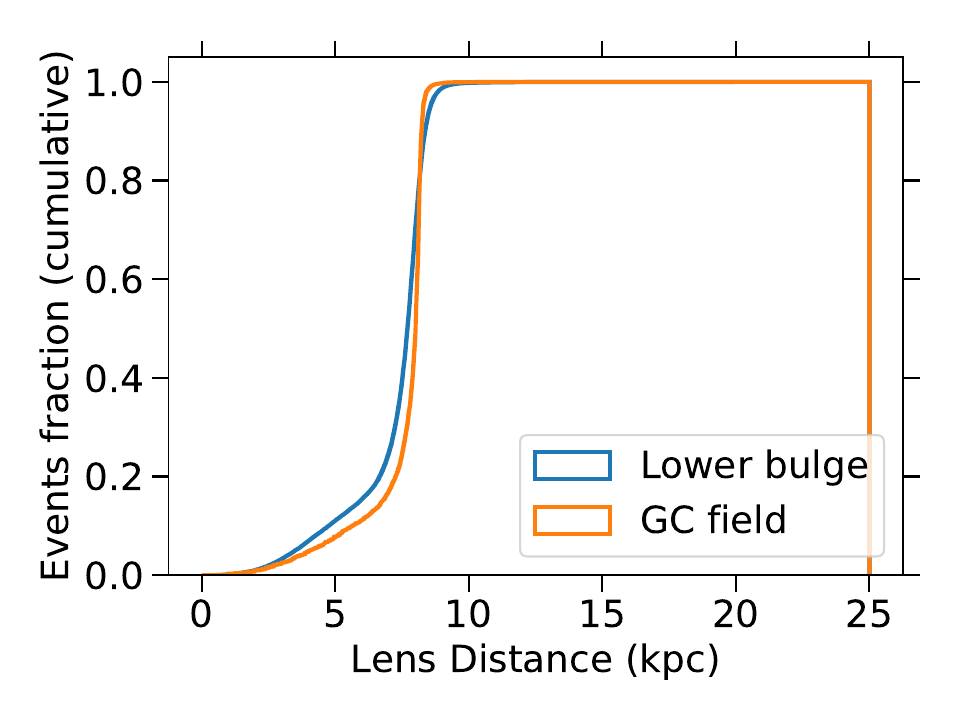}
    \includegraphics[width=0.49\linewidth]{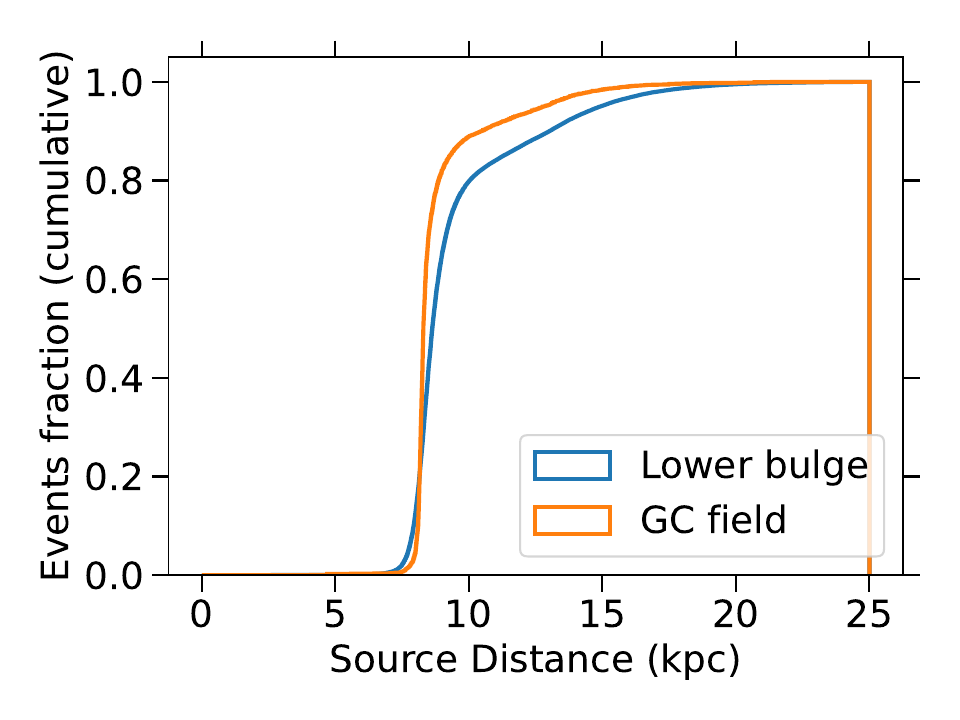}
    \caption{Distance distributions of lens (left) and source (right) stars in the simulated \iroman events. 
    The top panels show event counts per 0.5 kpc distance bin for all stars (purple, solid), the bulge (green, dashed), the nuclear stellar disk (pink, dot-dashed), and the thin + thick disks (brown, dotted). 
    The bottom panels show the cumulative fraction of events as a function of distance for the lower bulge fields (blue) and the Galactic Center field (orange).}
    \label{fig:roman_disthist}
\end{figure}

Figure \ref{fig:roman_disthist} shows the distance distributions of the lens and source stars for the RGBTDS fields. Median values and confidence interval ranges for lens and source distances in each subfield are provided in Table \ref{tab:cis}.
For both the contiguous lower bulge fields and the GC field, lens stars reside primarily in the bulge region, with a significant contribution from near-side disk stars. Source stars reside primarily in the bulge region as well, but with some rare near-disk source events allowed and a significant contribution from far-disk sources.  In the Galactic Center field, both the lens and source distances are packed more tightly around the Galactic Center at 8.2 kpc.

\citet{Shvartzvald2018} reported the first detection of a microlensing source star residing in the far-disk of the Milky Way via UKIRT, a discovery made possible by IR surveys targeting low absolute Galactic longitudes, where the survey can peer through the dusty plane into a still-dense region of the disk. \citet{Navarro2020b} also uncovered several candidate far-disk source events from the VVV survey. With these more distant source stars visible, the GBTDS is poised to detect the vast majority of its planets within the Galactic bulge.

\begin{deluxetable}{lllll}
\tabletypesize{\small}
\tablewidth{0pt}
\tablecaption{Typical distances to the lens and source stars for Roman-detectable events in each subfield, with median values and confidence intervals. \label{tab:cis}}
\tablehead{
    \colhead{Quantity} & 
    \colhead{Subfield} & 
    \colhead{Median} & 
    \colhead{68\% CI} & 
    \colhead{95\% CI}
}
\startdata
Lens distance (kpc) & Lower bulge & 7.7 & 6.1--8.2 & 2.7--8.8 \\
& GC & 8.0 & 6.9--8.2 & 3.0--8.4 \\
Source distance (kpc) & Lower bulge & 8.6 & 8.1--11.0 & 7.5--16.5 \\
& GC & 8.3 & 8.1--9.2 & 7.9--14.1 \\
\enddata
\end{deluxetable}

In Table \ref{tab:compfracs}, we quantify this effect by the stellar populations that lens and source stars belong to. The bulge will dominate both lens and source star populations for the contiguous lower bulge fields, at 80\% and 78\%, respectively. Here, 18\% of lenses and 20\% of sources belong to the thin disk, primarily near disk for lenses and far disk for sources. The thick disk contributes 1\% of lenses and 2\% of sources, while the halo and nuclear stellar disk contribute $<1$\% for each.

The GC field also has the largest lens and source contributions from the bulge population, at 47\% and 43\%, respectively. Here the NSD also contributes significantly at 38\% of lenses and 43\% of sources. The thin disk makes up 14\% of both lenses and sources, with $<1$\% of each coming from the thick disk and halo. For this field pointing directly in the Galactic plane rather than below it, the ratio of thin disk to bulge lenses and sources is higher than in the lower bulge due to the thin disk's small scale height (24\% versus 30\%). It is important to note however, that very significant uncertainties still exist in the SP-H25 model at the GC position, as discussed in the sections above and \citetalias{paperI}. 

\begin{deluxetable}{lrrrr}
\tabletypesize{\small}
\tablewidth{0pt}
\tablecaption{Percentage of predicted event lens and source stars for each GBTDS survey region that belong to each Galactic population. \label{tab:compfracs}}
\tablehead{
    \colhead{} & 
    \multicolumn{2}{c}{Lower Bulge} & 
    \multicolumn{2}{c}{Galactic Center} \\
    \cline{2-3} \cline{4-5}
    \colhead{Population} & 
    \colhead{lens} & 
    \colhead{source} & 
    \colhead{lens} & 
    \colhead{source}
}
\startdata
bulge  &  80.3  &  77.7  &  46.8  &  42.8 \\
halo  &  0.1  &  0.1  &  0.0  &  0.0 \\
nuclear stellar disk  &  0.3  &  0.3  &  38.2  &  42.9 \\
thick disk (near)  &  1.0  &  0.0  &  0.6  &  0.0 \\
thick disk (far)  &  0.0  &  1.9  &  0.0  &  0.2 \\
thin disk (near)  &  17.8  &  0.5  &  14.3  &  0.5 \\
thin disk (far)  &  0.5  &  19.5  &  0.2  &  13.5 \\
\enddata
\end{deluxetable}

\subsection{Microlensing Parameter Distributions}

\begin{figure}
    \centering
    \includegraphics[width=0.32\linewidth]{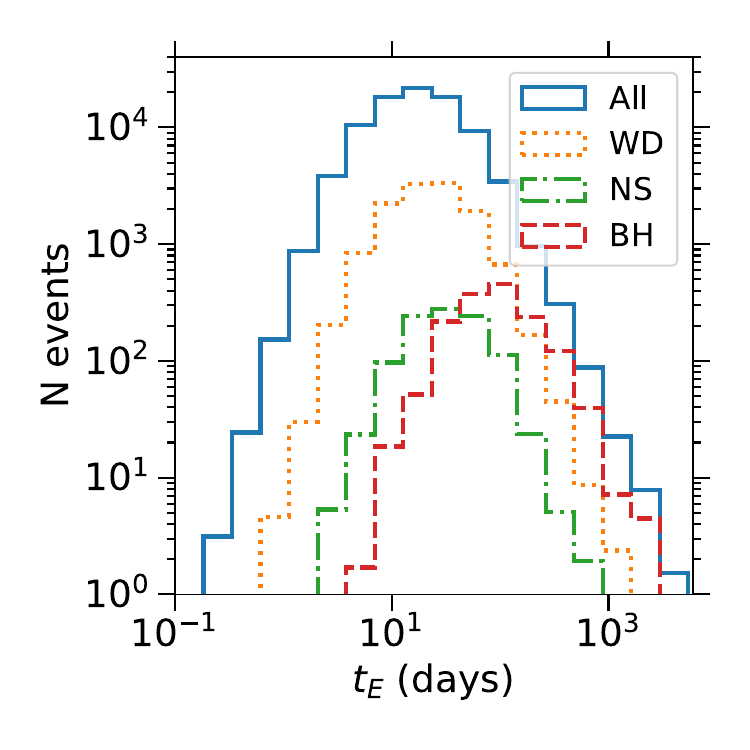}
    \includegraphics[width=0.32\linewidth]{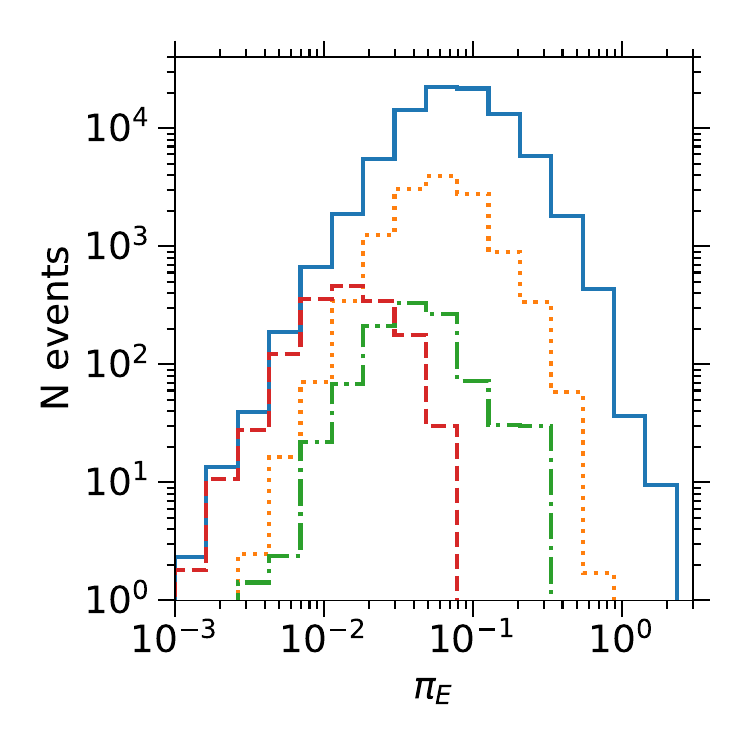}
    \includegraphics[width=0.32\linewidth]{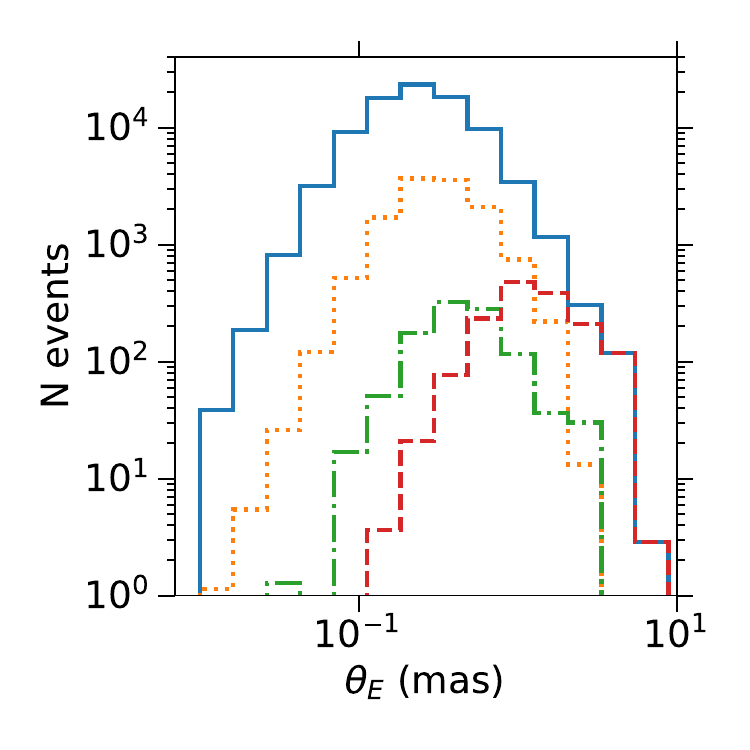}
    \caption{Key microlensing event parameter distributions for all simulated Roman events (blue, solid), white dwarf lens events (orange, dotted), neutron star lens events (green, dot-dashed), and black hole lens events (red, dashed). The five contiguous lower bulge fields and Galactic Center field are all included.}
    \label{fig:lenstype}
\end{figure}

Figure \ref{fig:lenstype} shows the distributions of the simulated events in timescale $t_E$, microlensing parallax $\pi_E$, and angular Einstein ring radius $\theta_E$ for all events and by stellar remnant type. 
At low $\pi_E$ and high $\theta_E$, black hole (BH) events make up nearly all events. BHs also make up a significant fraction of events at high $t_E$, but there is no clear cutoff where all events are BHs. White dwarf and neutron star populations are indistinguishable from the overall event distribution in these 1-dimensional views, but a multi-dimensional examination may clearly delineate remnant populations, especially when natal kicks are present \citep[see e.g.][]{Lam2020, Kaczmarek2026}. We note that our model (SP-H25) does not include natal kicks.

We also provide median and 68\% and 95\% confidence interval values for each of these three parameters by lens type and subfield in Table \ref{tab:lenstype}. The majority of events have stellar lenses, so stars dominate the total statistics. Moving toward higher mass lenses, from stars through BHs, we see that timescales increase, microlensing parallax decreases, and Einstein radius increases. One key difference to note when we separate out the lower bulge and GC events is that the GC events tend to have shorter timescales, smaller microlensing parallax, and smaller Einstein radii. This is because the lens and source star populations are more compressed in distance space due to the nuclear stellar disk population, resulting in smaller relative parallaxes. The measurement of dark lens masses depends on the strength of the astrometric microlensing signal, which is proportional to the Einstein radius. Thus, we should expect a lower fraction of black hole and other compact object events in the GC field to result in precise measurements, when compared to those detected in the lower bulge.

\begin{deluxetable}{lllrrrrrrr}
\tabletypesize{\small}
\tablewidth{0pt}
\tablecaption{Typical values of microlensing parameters for Roman-detectable events across survey sub-fields and lens types, quantified in medians and confidence intervals. \label{tab:lenstype}}
\tablehead{
    \colhead{} & 
    \colhead{} & 
    \colhead{} & 
    \multicolumn{3}{c}{Lower Bulge} & 
    \multicolumn{3}{c}{Galactic Center} \\
    \cline{4-6} \cline{7-9}
    \colhead{Quantity} & 
    \colhead{Symbol} &
    \colhead{Lens type} & 
    \colhead{Median} & 
    \colhead{68\% CI} & 
    \colhead{95\% CI} & 
    \colhead{Median} & 
    \colhead{68\% CI} & 
    \colhead{95\% CI}
}
\startdata
Timescale (days) & $t_E$ & All & 18 & 7--44 & 3--115 & 13 & 5--36 & 2--103 \\
 &  & Star & 16 & 7--40 & 3--96 & 12 & 4--33 & 2--92 \\
 & & WD & 23 & 10--52 & 5--122 & 18 & 7--44 & 3--107 \\
 & & NS & 33 & 15--69 & 8--160 & 27 & 10--106 & 5--113 \\
 & & BH & 88 & 41--211 & 18--606 & 62 & 32--127 & 11--420 \\
 \hline
Microlens parallax & $\pi_E$ & All & 0.082 & 0.042--0.165 & 0.019--0.349 & 0.054 & 0.025--0.127 & 0.012--0.300 \\
 &  & Star & 0.089 & 0.047--0.176 & 0.025--0.372 & 0.058 & 0.028--0.136 & 0.014--0.313 \\
 & & WD & 0.061 & 0.036--0.110 & 0.020--0.224 & 0.041 & 0.021--0.095 & 0.012--0.250 \\
 & & NS & 0.042 & 0.026--0.073 & 0.015--0.159 & 0.028 & 0.014--0.132 & 0.008--0.272 \\
 & & BH & 0.015 & 0.009--0.027 & 0.005--0.046 & 0.010 & 0.006--0.018 & 0.003--0.067 \\
 \hline
Einstein radius (mas) & $\theta_E$ & All & 0.25 & 0.13--0.51 & 0.07--1.15 & 0.17 & 0.08--0.41 & 0.04--0.95 \\
 &  & Star & 0.23 & 0.12--0.46 & 0.06--0.93 & 0.15 & 0.07--0.36 & 0.03--0.79 \\
 & & WD & 0.32 & 0.19--0.59 & 0.11--1.16 & 0.22 & 0.11--0.52 & 0.06--1.13 \\
 & & NS & 0.46 & 0.29--0.81 & 0.17--1.82 & 0.30 & 0.16--1.53 & 0.09--2.86 \\
 & & BH & 1.31 & 0.73--2.48 & 0.39--4.31 & 0.87 & 0.40--1.51 & 0.20--4.41 \\
\enddata
\end{deluxetable}

\begin{figure}
    \centering
    \includegraphics[width=0.49\linewidth]{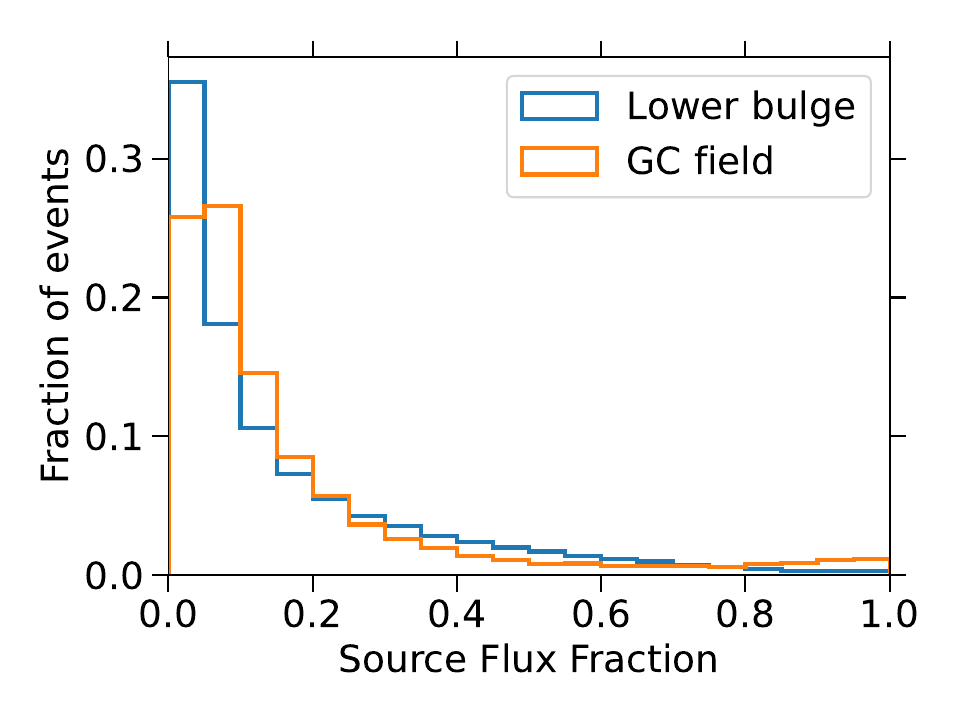}
    \caption{Distribution of the fraction of observed flux in the aperture that comes from the source star for lower bulge fields (blue) and the Galactic Center field (orange).}
    \label{fig:roman_blends}
\end{figure}

Figure \ref{fig:roman_blends} shows the distribution of the source flux fraction ($f_{s} = F_s/(F_s + F_l + F_n)$, where $F_s$, $F_l$, and $F_n$ are the flux from the source, lens, and any neighbor stars, respectively). This highlights that it should not be assumed, despite \iromann's high spatial resolution, that the majority of events will be unblended. In fact, the source star contributes less than half of the light in the aperture for most of these events. For the lower bulge, the median $f_s$ is 0.09 [0.02--0.34, 68\% CI, 0.01--0.72, 95\% CI]. For the GC, the median $f_s$ is 0.09 [0.04--0.29, 68\% CI; 0.01--0.89, 85\% CI]. 

It is worth noting that the way microlensing simulators estimate blending can have a significant impact on their output. {\tt gulls} creates a model (noiseless) image with the target and neighbor star PSFs. It calculates the amount of flux present in an aperture centered on the source from the neighbor stars to estimate blending (a 3x3-pixel square aperture for $F146$, with Roman's 0.11 arcsec/pixel scale). This results in blended light both from unresolved neighbors and from large PSF wings in more distant, bright stars. The latter may be more aptly described as background rather than blending, and this method may overestimate blending. On the other hand, {\tt PopSyCLE} estimates blending by tallying up total flux from any neighbor stars whose centroids are within some blend radius. For seeing-limited surveys, it uses half of the typical seeing, and for space-based it uses half the diffraction limit. This method likely underestimates blending as these radii are optimistic about our ability to resolve close stars in PSF extraction. Recent {\tt PopSyCLE} simulations in the GBTDS fields show significantly lower blending for their output events (S. Brooke et al. in prep.) than our {\tt gulls} results here show. The true blending distribution we will observe is likely between the values produced by each of these methods.

\subsection{Relative Proper Motions}

\begin{figure}
    \centering
    \includegraphics[width=0.50\linewidth]{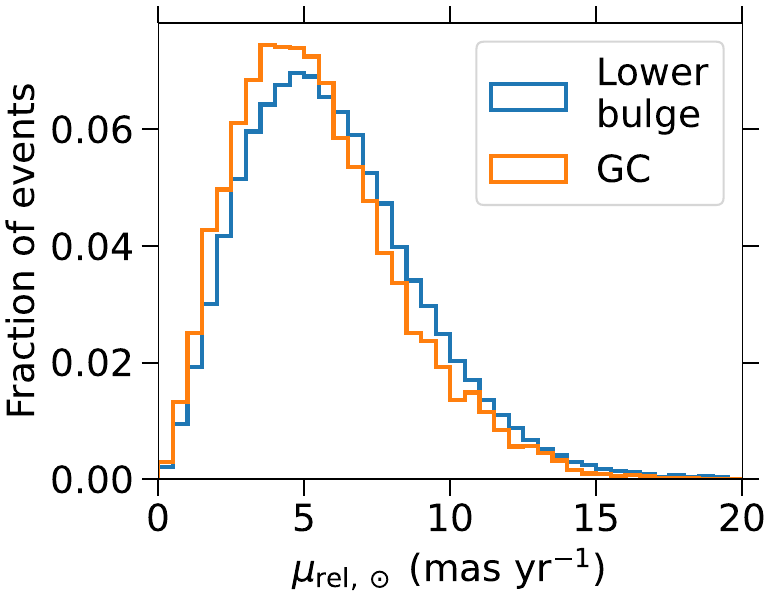}
    \includegraphics[width=0.475\linewidth]{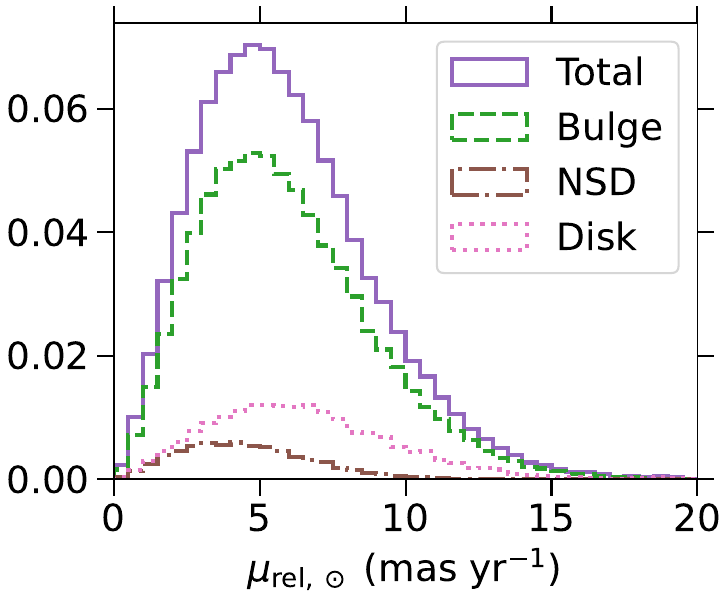}
    \includegraphics[width=0.50\linewidth]{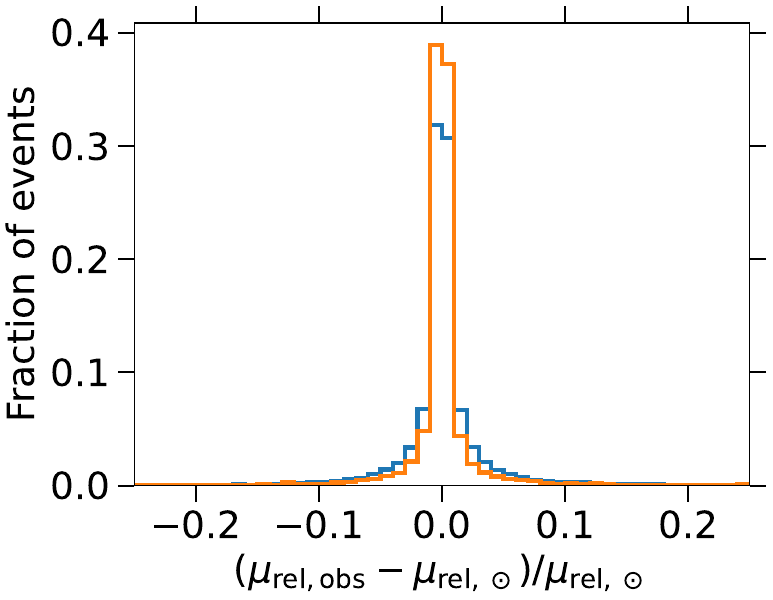}    
    \includegraphics[width=0.475\linewidth]{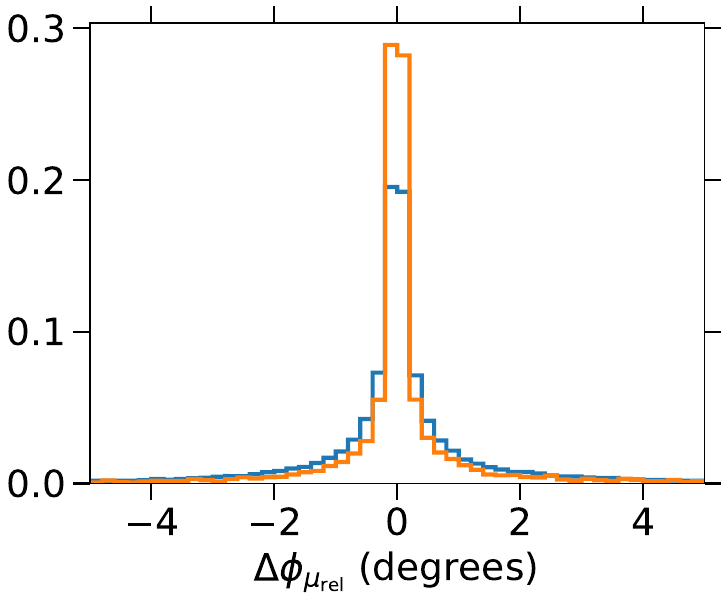}    
    \caption{Proper motion metrics for for simulated Roman events.
    The top left panel shows the distribution of relative proper motions in the Heliocentric frame for the lower bulge (blue) and GC (orange). The top right shows the same quantity separated by lens population instead of subfield, with all (purple, solid), bulge (green, dashed), nuclear stellar disk (pink, dot-dashed), and thin + thick disks (brown, dotted) lenses. The bottom left panel shows the fractional error of Roman-frame relative proper motion to heliocentric proper motion for events in the lower bulge (blue) and GC (orange) subfields. The bottom right panel shows the difference in relative proper motion direction between the Roman and heliocentric frames for each subfield.}
    \label{fig:murels}
\end{figure}

Figure \ref{fig:murels} shows the distribution of the lens-source relative proper motion $\mu_{\rm rel}$. 
The distribution of $\mu_{\rm rel}$ peaks at $\sim$5 mas/yr. The median value for events with disk lenses is $\mu_{\rm rel} = 6.2$ [3.4--9.5, 68\% CI; 1.5--13.5, 95\% CI]. The median value for events with bulge lenses is a bit lower at $\mu_{\rm rel} = 5.5$ [3.0--8.8, 68\% CI; 1.4--12.6, 95\% CI].

For the 5-year GBTDS baseline, events with $\mu_{\rm rel}\gtrsim5$ mas/yr that occur toward the beginning or end of the survey will separate by $\gtrsim$25 mas. At this separation, lenses with fluxes of $\simeq20$\% the source flux should be resolvable for flux measurements~\citep{Bennett2007}. For smaller separations, a measurement of the shift in the centroid of the unresolved lens and source between two filters can be used to measure the flux of the lens \citep{Bennett2007}. See \citet{Terry2026-mass} for more discussion on these methods for measuring the flux from the lenses in the GBTDS and their importance for estimating lens masses and distances. 

A challenge in the measurement of microlensing masses and distances is that some of the observable quantities are measured in an observer-centric reference frame (traditionally a geocentric frame, but for {\it Roman} this will be the spacecraft frame), and others are measured in a heliocentric frame. For example, the microlens timescale $t_{\rm E} = \theta_{\rm E}/\mu_{\rm rel}$ uses the relative proper motion as measured in an inertial frame moving tangent to the observer at a chosen reference time, usually $t_0$ (also defined in that frame), whereas $\mu_{\rm rel}$ measured as the lens and source separate will typically be measured in the heliocentric reference frame. The ratio of observer-centric to heliocentric quantities such as the relative proper motion will be~\citep[e.g.,][]{CalchiNovati2015}
\begin{equation}
\frac{\left|\boldsymbol{\mu}_{\rm rel,obs}\right|}{\left|\boldsymbol{\mu}_{\rm rel,\odot}\right|} = \frac{\left|{\tilde{\bf v}}_{\odot,\perp}+{\bf v}_{\rm obs,\perp}(t)\right|}{\left|\tilde{\bf v}_{\odot,\perp}\right|},
\end{equation}
where $\tilde{\bf v}_{\odot,\perp}=({\bf v_{\rm l,\perp}}-{\bf v}_{\rm s,\perp})D_{\rm s}/(D_{\rm s}-D_{\rm l})$ is the relative transverse velocity vector of the lens and source projected onto the solar system, and ${\bf v}_{\rm l,\perp}$, ${\bf v}_{\rm s,\perp}$, and ${\bf v}_{\rm obs,\perp}(t)$ are the lens, source, and observer's 2-dimensional velocity vectors perpendicular to the line of sight vector to the event, respectively. For events near the ecliptic plane, $|{\bf v}_{\rm obs,\perp}(t)|\lesssim 30$\,km\,s$^{-1}$ and $|{\bf v}_{\rm \odot,\perp}(t)|{\sim}100$--$1000$\,km\,s$^{-1}$~\citep{CalchiNovati2015}, with larger projected velocities typically indicating larger lens distances due to the projection factor. The transformation between heliocentric and observer-centric quantities requires knowledge of the microlens parallax vector, which is not always available. However, as {\it Roman} will observe the bulge around quadrature, its projected velocity will approach zero and the ratio of heliocentric and observer-centric quantities will approach unity, and the angle between them will approach zero, allowing them to be assumed to be the same. To assess the error induced by this assumption we computed the fractional error $\left|\boldsymbol{\mu}_{\rm rel,obs} - \boldsymbol{\mu}_{\rm rel,\odot}\right|/\left|\boldsymbol{\mu}_{\rm rel,\odot}\right|$ and angle difference of the relative proper motion vectors $\arg\left(\boldsymbol{\mu}_{\rm rel,obs}\right)-\arg\left(\boldsymbol{\mu}_{\rm rel,\odot}\right)$ for the detected events and plot their distributions in Figure~\ref{fig:murels}. 
Thus assumption leads to a fractional error of $\leq 1.4$\% and vector direction error of $\leq 0.8^\circ$ for 68\% of our events.
The tails of these error distributions include some large deviations that tend to be events with nearby lenses with larger parallax, which is more likely to be measureable or constrained by Roman observations. Of the 1100 events in our sample with large fractional error on proper motions ($>$20\%), 1032 have $\pi_E>0.1$, and 779 have $\pi_E>0.2$.
Therefore, there are likely to be very few events for which the application of the wrong quantity (heliocentric or observer-centric) would result in a significant error in the analysis.

\subsection{Ground-based Microlensing Detectability}
In the pre-Roman era, microlensing surveys toward the Galactic bulge have been performed from the ground, primarily at optical wavelengths. The long-running, dedicated microlensing surveys that are currently operating include the Optical Gravitational Lensing Experiment \citep[OGLE;][]{Udalski2015}, Microlensing Observations in Astropysics \citep[MOA;][]{Bond2001,Sumi2003}, and the Korean Microlensing Telescope Network \citep[KMTNet;][]{Kim2016}. Extending beyond the optical, the PRime-focus Infrared Microlensing Experiment \citep[PRIME;][]{Sumi2025} began in 2024, adding survey fields in the Galactic Center and Plane which optical surveys typically avoid due to extremely high extinction ($A_{Ks}\sim2.5$). These surveys will provide additional coverage of Roman events from a distant viewpoint on Earth, continuing through the Summer observing gaps.

While a detailed simulation of ground-based observations taken contemporaneously with the RGBTDS is beyond the scope of this work, we provide some rough estimates to motivate plans for coordination. With no accounting for ground-based blending, photometric errors, or season/cadence coverage, we filter our simulated events only by source magnitude at baseline. We use Vega mag cuts of $I < 21$ and $H < 18.5$ to approximate the OGLE and PRIME survey sensitivities, respectively. In the lower bulge fields, 4\% of events meet the I-band limit, and 8\% for H-band. For the full lower bulge event sample, this is 2900 and 5700 events for I-band and H-band, respectively, where 980 and 1900 have $|u_0|\leq 1$.
In the Galactic center field, none of our simulated events meet the $I$-band limit, and 6\% do for $H$-band.
For the full Galactic center event sample, this is 890 events for H-band, where 310 have $|u_0|\leq 1$. 
Additionally, ground-based surveys may detect some high-magnification events during the event despite not detecting the source at baseline.

\section{Discussion}\label{sec:discussion}

\subsection{Comparison with Penny et al. (2019)}
\begin{figure}
    \centering
    \includegraphics[width=0.8\linewidth]{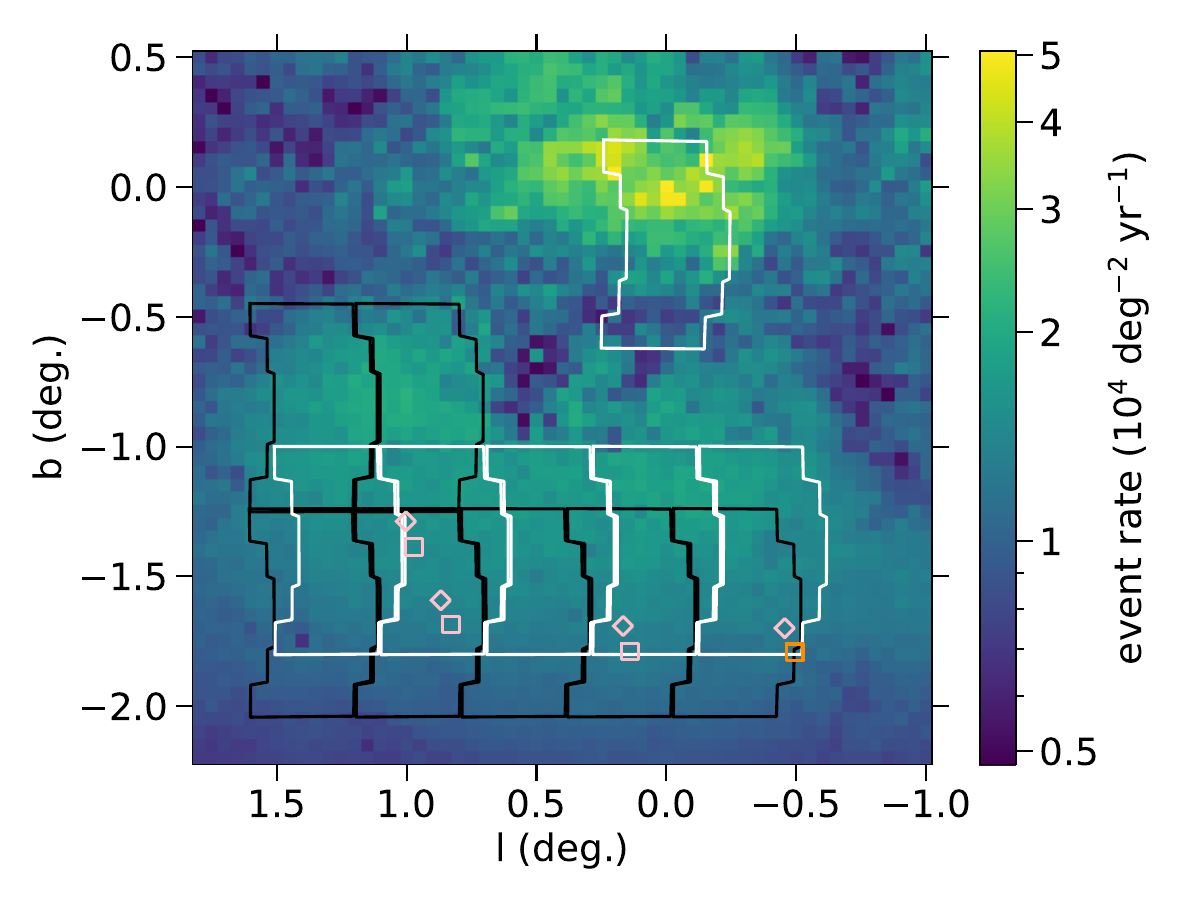}
    \caption{Microlensing event rate map used in the {\tt gulls} simulations, with a finer grid over a smaller region than that shown in Figure \ref{fig:roman_rates}. This is the underlying event rate for source stars with F146$_{\rm AB}<$25, not the {\tt gulls} $\chi^2$-selected sample. The final pre-commissioning survey plan (Spring alignment) is outlined in white, and the Cycle 7 design applied by \citetalias{Penny2019} is outlined in black. We also show the HST Roman precursor program fields discussed in Appendix \ref{sec:hst} in as small pink squares, with the orange square (the southwest-most HST field) marking the one with overlapping infrared HST data.}
    \label{fig:cycle7}
\end{figure}

\citetalias{Penny2019} predicted 54,000 with $|u_0|<3$ and 27,000 events with $|u_0|<1$ for the Cycle 7 survey layout with 7 lower bulge fields and no GC field (see Figure \ref{fig:cycle7}. These yields were scaled from BGM1106-based simulations by two factors because the model under-predicted star counts and microlensing event rates. This includes a star count factor of 1.33 based on I-band star counts from HST \citep{Calamida2015}, and a microlensing event rate (per star) factor of 2.11 based on MOA \citep{Sumi2016} observed optical event rates. Note that these MOA rates were overestimated by $\sim$30\% due to issues with photometric calibration \citep{Nunota2025}. 

We compare this result to ours for a similar scaling scheme, calculating one scaling factor from optical star counts in the bulge and another from observed optical event rates. We include only the lower bulge fields to compare our results, with the final survey footprint including 5 fields in the contiguous area. In \citetalias{paperI}, we compared SP-H25 model luminosity functions to the WFC3 Bulge Treasury Program \citep{Brown2009,Brown2010}. We compute a star count correction for I-band stars as the ratio of observed to simulated star counts. We select magnitude bins where observed completeness was between 80-105\%, between 16-24.5 mag (ST), arriving at a factor of 0.92. In \citetalias{paperI}, we also examined our simulated event rates against observed values from OGLE \citep{Mroz2019}, finding that event rate per star was over-predicted by 20\% toward the Roman fields ($-3^\circ<b<1^\circ$, $-3^\circ<l<2^\circ$), which we apply as a scaling factor of $1/1.2=0.83$. We also scale by a factor of $7/5$ to account for the difference in lower bulge survey field count. Adopting these scaling factors, our predicted yield for the 7 GBTDS fields would be 76,9000 with $|u_0|<3$ and 39,900 with $|u_0|<1$, about a 45\% increase from the \citetalias{Penny2019} predictions. 

Applying our star count and optical event rate corrections described above to our yields for the final pre-commissioning GBTDS survey plan with 5 lower bulge fields plus GC, the total yield is 66,900 for $|u_0|<3$ and 36,100 for $|u_0|<1$. However, we do not consider these scaled yields to necessarily be more accurate than our unscaled result. An appropriate scaling factor for optical star counts and rates may be quite different from that for near-infrared, as the source star population for a deep infrared survey is quite different (including many more distant stars) from that of a shallower optical survey. As shown in \citetalias{paperI}, our event rates are consistent with the observed UKIRT near-IR event rates \citep{Wen2023}, although these are subject to large uncertainties and a lack of detection efficiency correction (making them lower limits).

\subsection{Systematic Uncertainties}
The comparison with \citetalias{Penny2019} shows that the underlying differences between the models have a strong impact on estimated survey yields despite scaling corrections from observational data. One key factor that differs between the underlying models is angle of the Galactic bar, which is 12.5$^\circ$ in BGM1106 and $29.4^\circ$ in SP-H25. This has a significant impact on the line-of-sight distribution of star counts, as well as the typical relative lens-source proper motions. 
Some observational results in recent years favor an intermediate bar angle of $\sim$20$^\circ$ \citep[e.g.][]{Paterson2020}.
Another significant difference is the initial mass function (IMF). BGM1106 uses a power law IMF of $dN / dM \propto M^{-1.0}$ for the bulge with a lower mass limit of 0.15M$_\odot$. We note that their disk populations use a more typical slope and extend down to 0.08M$_\odot$  SP-H25 uses a typical broken power law \citep{Kroupa2001} between 0.08--100.0M$_\odot$. \citetalias{Penny2019} showed that the BGM1106 IMF produced a luminosity function with a more shallow slope than observed in the main sequence range. The addition of lower mass stars and brown dwarfs would decrease the mean event timescale and increase the overall event rate and optical depth.

While a full propagation of all uncertainties in the Galactic model is beyond the scope of this work, we examine one key dimension here as a systematic uncertainty in this simulation. We roughly estimate the impact of a longer bar at a smaller angle on our yield predictions by examining event rates for a modified version of our SP-H25 model where we use a 20$^\circ$ bar angle. The nominal SP-H25 model uses an angle of 29.4$^\circ$ and major axis scale length of 0.67 kpc. We adopt a scale length of  $\sin(29.4^\circ)/\sin(20^\circ) \times 0.67$ kpc $ = 0.96$ kpc to maintain the corresponding angular length on-sky. In this modified bulge model, we scale the central mass density by $0.67/0.96$ to maintain the same total bulge mass. We scale this value with the same star count and event rate correction method described in the previous paragraphs, re-computed for the alternative model. Here, we apply a factor of 0.93 for the HST I-band star counts and 0.81 for the OGLE I-band event rates. 
We follow the methods in \S\ref{sec:maps} to compute the underlying F146$_{\rm source, AB}<25$ event rates for this alternative model for sample sightlines with 0.2$^\circ$ spacing from $-1.0^\circ \leq l \leq 1.8^\circ$ at $b=-1.4^\circ$. The scaled event rate per square degree in these fields, which translates most directly to total survey yield, is 6\% lower for this model than for the nominal SP-H25 model. 


\subsection{Remaining Limitations}
With newly available RGBTDS precursor imaging in the lower bulge fields (see \S\ref{sec:hst}), we found general agreement within 20\% for star counts, with clear shortcomings in the extinction model along some sightlines producing offsets of up to 0.5 mag in V-band luminosity functions. 
At the time of writing \citetalias{paperI}, the available deep data sets in the RGBTDS fields were very limited. 
This comparison provides additional evidence that our model performs well in the lower bulge region.
Given the model's performance against observational data in this series, the predictions provided for the contiguous lower bulge fields in the RGBTDS are expected to be more reliable than those for the Galactic Center field. 
The extinction-related inaccuracies are less problematic in near-IR simulations than optical.

Our model over-predicts observed optical microlensing event rates per source toward the Roman fields by $\sim$20\%, but comparisons to the limited IR survey event rates available are inconclusive. The IR luminosity function comparison in \S\ref{sec:hst} shows that our model may overpredict the number of red clump (RC) stars. RC stars contribute significantly to the microlensing source star populations in typical optical microlensing surveys (6\% of $I_{\rm source,Vega}<21$ events in our OGLE simulation). The RGBTDS's near-IR filters and significantly improved depth means that source population will be dominated by main sequence stars which are typically fainter but significantly more common that RC stars (with RC stars only contributing 0.1\% for F146$_{\rm source,AB}<25$ events). Because our luminosity functions show better agreement with the observed number counts of stars fainter than the RC, we expect any RC-related overprediction of OGLE event rates to be more significant than the impact on our Roman simulation.

Thus far, Roman microlensing simulations have not included a detailed examination of additional Galactic components including the Nuclear Stellar Disk (NSD) and the Nuclear Star Cluster (NSC). The {\tt genstars} Galactic model code \citep{Koshimoto2022} includes an NSD adopted from \citet{Sormani2022}, the same model which we include in SP-H25. However, the SP-H25's Galactic model performance is still poor at $|b|\lesssim0.5^\circ$, and {\tt genstars}' difference in performance has not been examined in a publication. \citet{Kondo2023}, however, have shown the importance of the NSD's inclusion for predicting near-IR microlensing survey yields toward the Galactic Center for the PRime-focus Infrared Microlensing Experiment. 
Improved handling of these additional Galactic Center populations, including the addition of an NSC population, will be necessary to accurately predict and interpret the RGBTDS' GC field's results. 

Additionally, this work does not include brown dwarfs or binary systems. The inclusion of brown dwarfs would add a tail of short-timescale events due to low mass lenses \citep[see e.g.][]{Awiphan2016}. Their impact on event rates and optical depth, however, depends on whether the brown dwarfs are added onto the existing stellar simulation (increasing rates and optical depth) or replacing selected stars (decreasing optical depth, with impact on event rates depending on additional factors). The inclusion of binary systems in a microlensing simulation tends to increase event timescales, though the impacts on optical depth and event rate depend on implementation details, as well as crowding and resolution for blending effects \citep[see e.g.][]{Abrams2025}. The upcoming release of {\tt SynthPop} version 2 incorporates stellar multiplicity. A {\tt PopSyCLE} simulation run using {\tt SynthPop} as the underlying Galactic model with binary systems and brown dwarfs is in progress to assess the impact of these additions, as well the addition of a Nuclear Star Cluster population (S. Brooke et al, in prep.; R. Patlak et al, in prep.).

\section{Conclusion} \label{sec:concl}
We have presented predicted Roman Galactic Bulge Time Domain Survey (RGBTDS) microlensing yields via our \synthpop Galactic model implementation abbreviated as SP-H25. \citetalias{paperI} showed that the model and data agree well in star counts and kinematics across much of the Galactic bulge but show some significant deviations within $|b|<1^\circ$. 

Here, we showed the underlying microlensing event rates, timescales, and optical depths predicted by this model in the primary GTBDS filter (F146). Our updated yield estimates are significantly higher ($\sim$60\%) than those presented by \citet{Penny2019} due to differences in underlying the Galactic models. We discussed the improvements made in our updated model but also note remaining limitations and systematic uncertainties.

We have provided expected distributions of key microlensing parameters for Roman-detectable events including the following: lens distance, source distance, Galactic population of origin, timescale, microlensing parallax, Einstein ring radii, blending, and relative proper motion. The {\tt gulls} event catalogs described in \S\ref{sec:galcontext} and select histogram data are available via Zenodo \citep{huston_2026_25310659}.

Within the \synthpopp framework, both \iromann's Galactic Bulge Time Domain Survey and Galactic Plane Survey will provide valuable new data sets for further model refinement. Version 2 of the \synthpop framework is nearly ready for public release and will remove some inefficiencies, assumptions, and inaccuracies of the prior versions presented in this work, providing an improved platform on which to perform a model re-optimization.

\begin{acknowledgments}
The authors acknowledge important {\tt SynthPop} development contributions from Jonas Kl\"uter, Samson Johnson, and Abigail Aronica. 
We also thank Naoki Koshimoto and Dylan Paterson for useful discussions in the continued development and testing of {\tt SynthPop}. 
MJH thanks their PhD thesis committee (advisor Jason Wright, Ian Czekala, Caryl Gronwall, Kevin Luhman, and Sarah Shandera) for useful discussions around a preliminary version of this work.

MJH is supported by the Heising-Simons Foundation under grant No. 2022-3542. 
ALC was supported by NASA award 80NSSC24M0022 and conducted portions of this research on the Unity Cluster of the College of Arts and Sciences at the Ohio State University. 
MN acknowledges support from NASA award 80NSSC24K0881. 
MTP was supported by NASA awards 80NSSC24M0022 and 80NSSC24K0881, and portions of this research were conducted with high performance computing resources provided by Louisiana State University (\url{http://www.hpc.lsu.edu}).

JH’s research was supported by an appointment to the
NASA Postdoctoral Program at the NASA Goddard Space Flight Center,
administered by Oak Ridge Associated Universities under contract with
NASA.

Funding for the Roman Galactic Exoplanet Survey Project Infrastructure Team is provided by the Nancy Grace Roman Space Telescope Project through the National Aeronautics and Space Administration grant 80NSSC24M0022, by The Ohio State University through the Thomas Jefferson Chair for Space Exploration endowment, and by the Vanderbilt Initiative in Data-intensive Astrophysics (VIDA). 

This research has made use of NASA’s Astrophysics Data System. 
\end{acknowledgments}

\vspace{5mm}

\software{SynthPop (\citetalias{synthpopI}~\citeyear{synthpopI}, \citealp{huston_2026_20334473}), {\tt gulls} \citep{Penny2013,Penny2019}, astropy \citep{astropy:2013,astropy:2018,astropy:2022}, h5py \citep{andrew_collette_2023_7560547}, numpy \citep{harris2020array}, pandas \citep{mckinney-proc-scipy-2010,reback2020pandas}, scipy \citep{2020SciPy-NMeth}, SPISEA \citep{Hosek2020,Begbie2026}, stsynphot \citep{STScIDevelopmentTeam2020}, synphot \citep{STScIDevelopmentTeam2018}}

\bibliography{refs}{}
\bibliographystyle{aasjournalv7}

\appendix
\section{Model Re-evaluation: RGBTDS Precursor Hubble Survey}\label{sec:hst}
A significant concern of planning efforts for the GBTDS to date has been the lack of high-resolution star count data in the fields that Galactic models suggest are optimal for microlensing. 
\citet[][hereafter \citetalias{Terry2026}]{Terry2026} presented an early release catalog of HST-imaged stars for 8 bulge fields in F606W (V) and F814 (I), which provides the first opportunity to test a population synthesis model against deep imaging in the region. This is an early subset of the GO-17776 \citep{Terry2024} campaign that provides precursor images across much of the RGBTDS' lower bulge fields, which upon completion will include a total of 354 fields (177 visits with parallel ACS and WFC3 imaging) totaling $\sim$1.2 square degrees. Additionally, HST programs GO-17173 \citep{Nataf2022} and GO-17923 \citep{Nataf2025} provide IR imaging overlapping with 17 of these fields for the analysis of extinction in the RGBTDS fields, which will be presented by D. M. Nataf et al. (in prep.). One of these overlapping fields (HD138\_ACSWFC at l=-0.49$^\circ$, b=-0.79$^\circ$) is included in a high-level science product (HLSP) for this program, which is hosted by STScI\footnote{\url{https://archive.stsci.edu/hlsp/thor}}. We use the version 1.1 early-release catalog with corrected photometric zero points. Our comparisons include only the catalog stars, with no completeness corrections available at this time. The positions of the early release fields on-sky and with respect to the GBTDS fields are shown in Figure \ref{fig:cycle7}.

\begin{figure}
    \centering
    \includegraphics[width=\linewidth]{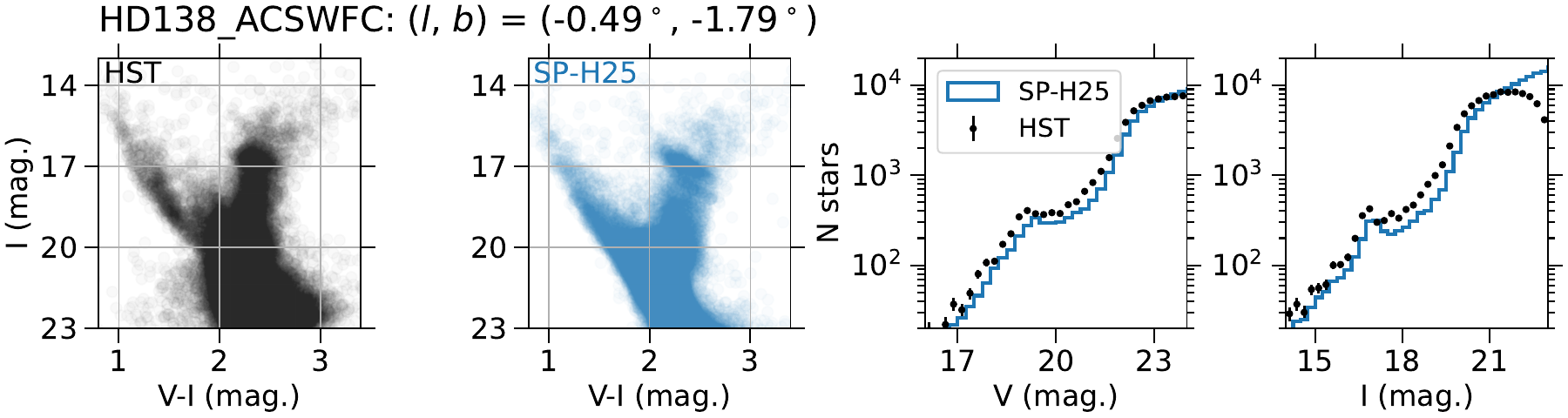}
    \includegraphics[width=\linewidth]{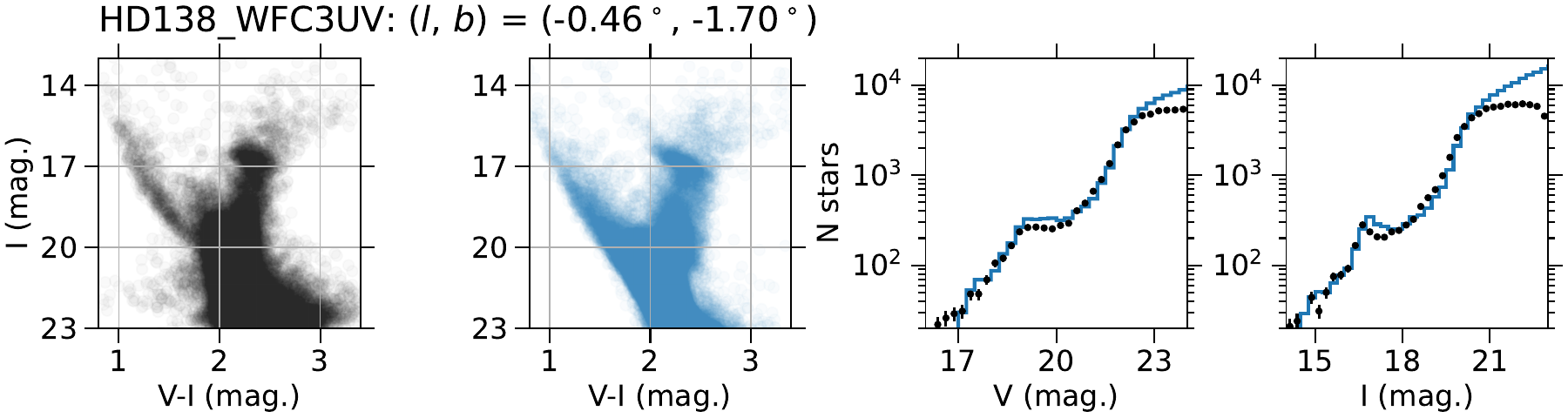}
    \includegraphics[width=\linewidth]{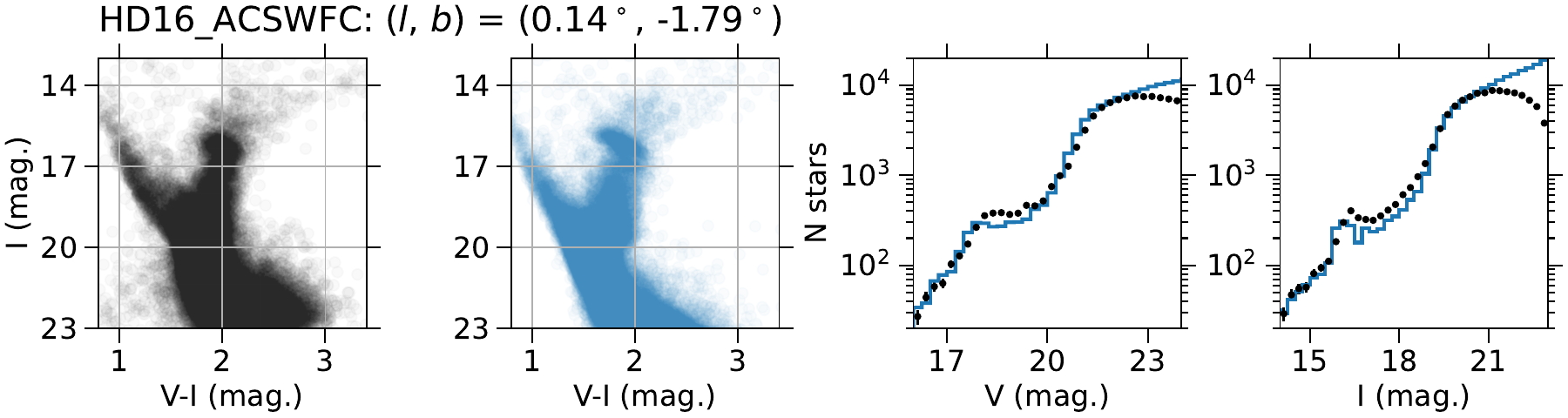}
    \includegraphics[width=\linewidth]{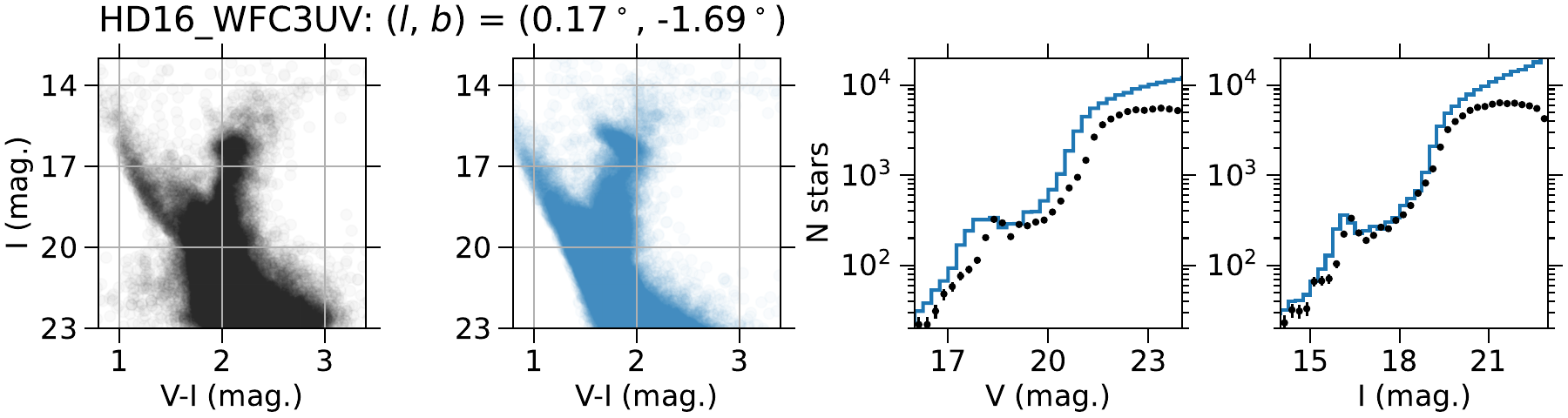}
    \caption{Model-data comparisons for the \citetalias{Terry2026} Roman-precursor Hubble survey. The left side shows color-magnitude diagrams for HST (black) and the SP-H25 model (blue). The right side shows luminosity functions in V- and I-band Vega magnitudes. Each row presents a subfield of the \citetalias{Terry2026} early-release catalog v1.1.}
    \label{fig:hst_optical}
\end{figure}

\begin{figure}
    \centering
    \includegraphics[width=\linewidth]{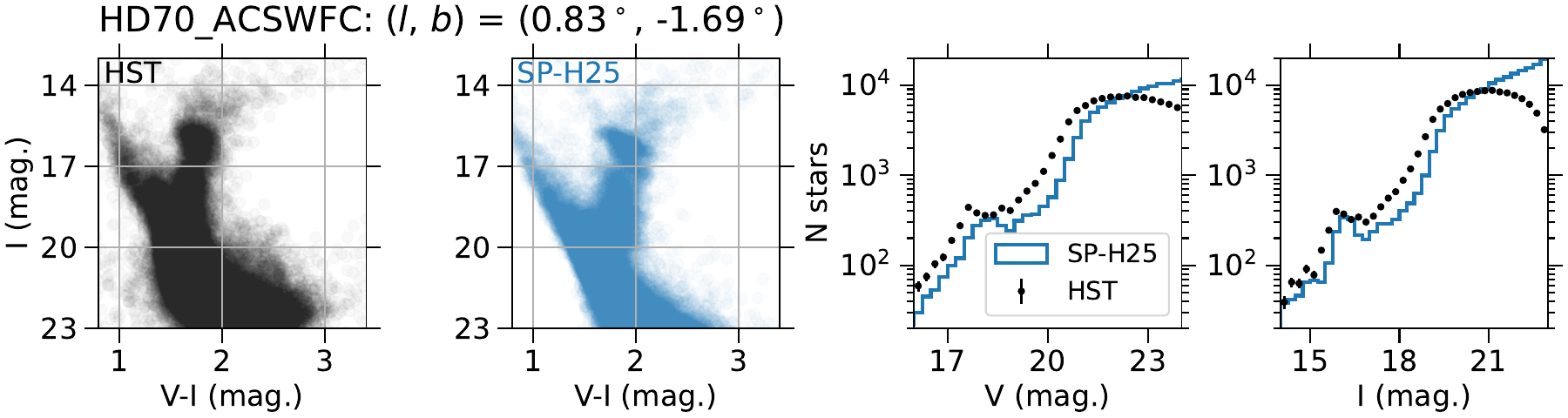}
    \includegraphics[width=\linewidth]{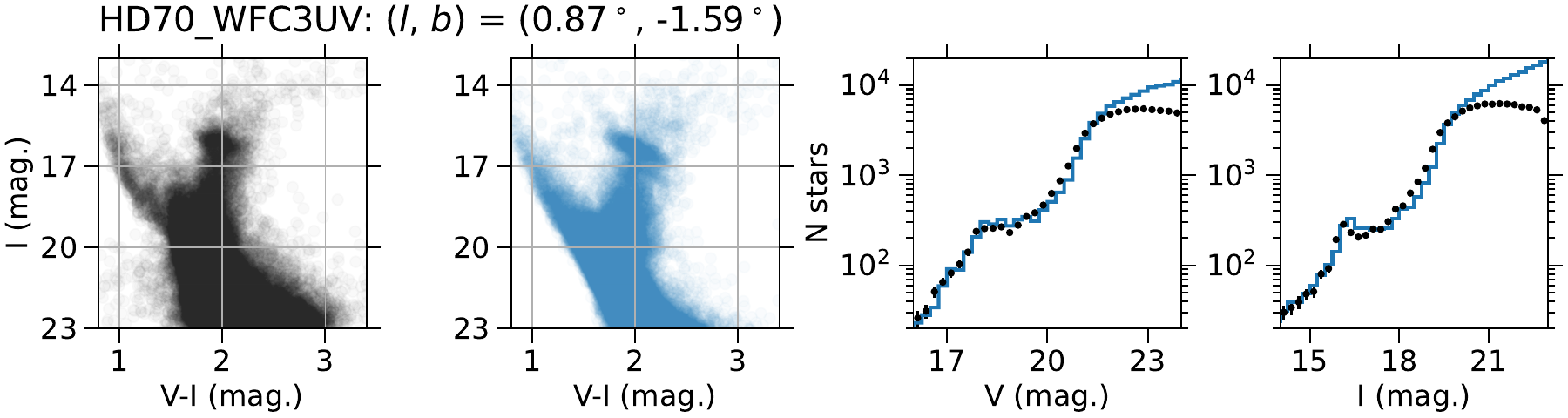}
    \includegraphics[width=\linewidth]{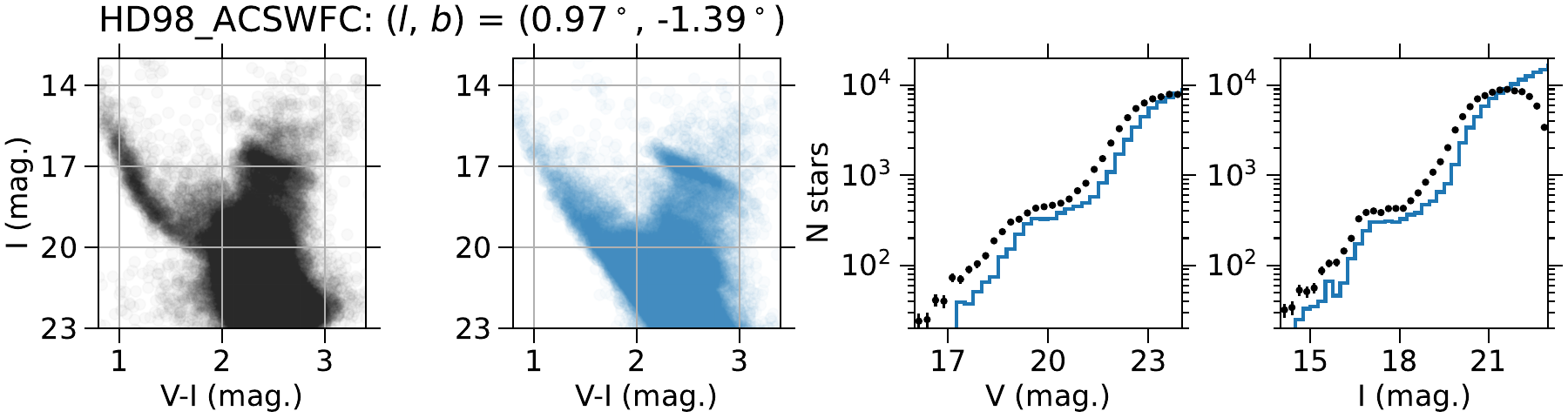}
    \includegraphics[width=\linewidth]{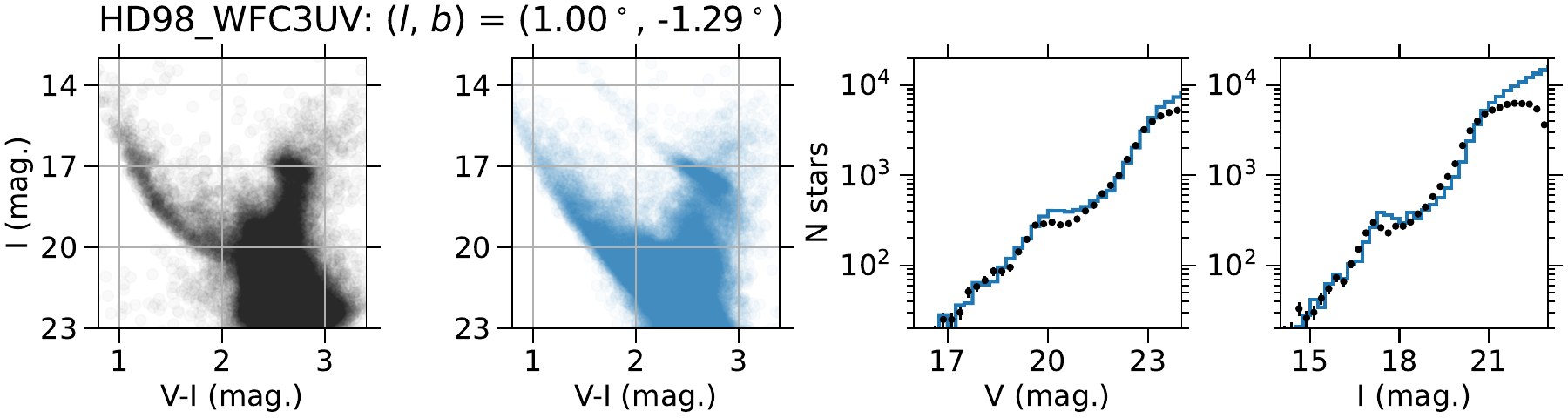}
    \caption{Same as Figure \ref{fig:hst_optical} for the four remaining subfields.}
    \label{fig:hst_optical_p2}
\end{figure}

Here, we present additional comparisons between our model and data from this program, which provides the highest-resolution imaging of the RGBTDS lower bulge fields available to date. Figures \ref{fig:hst_optical}-\ref{fig:hst_optical_p2} show color-magnitude diagrams (CMDs) and luminosity functions (LFs) from the \citetalias{Terry2026} catalog and the SP-H25 model across all 8 early-release fields.
In the optical LFs, the produced star counts agree well where completeness is high (V$\lesssim$22), typically within 20\%. In some fields, there is a horizontal offset of up to $\pm$0.5 mag between the observed and simulated LFs in the horizontal direction, which suggests inaccuracies in the extinction map along some sight lines of $\Delta$A$_{\rm Ks}$ $\lesssim$0.04, or spatial variation from our applied extinction law. In the CMDs, we again see the issue discussed in \citetalias{paperI} where the simulated red clump is more extended in color-space than the observed one.

For a significant fraction of the early-release HST fields, we observe populations of blue straggler stars (BSSs), which are not currently generated in {\tt SynthPop} as it does not perform binary system evolution. 
BSSs are defined as stars that are brighter and bluer than the turn-off of the stellar population they belong to assuming the same age for those stars and that population, as a result of new material added on via mergers. 
This BSS population is observed in nearly all of the HST CMDs. They are particularly evident along sightlines where the foreground blue disk star population is in front of nearly all of the intervening dust, which results in significant separation between the foreground disk stars and the background BSSs.

\begin{figure}
    \centering
    \includegraphics[width=0.67\linewidth]{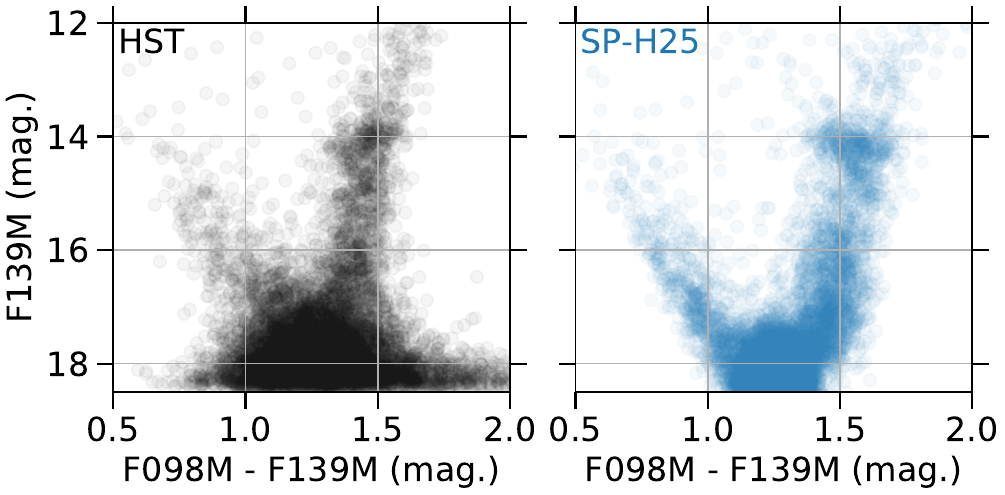}
    \includegraphics[width=\linewidth]{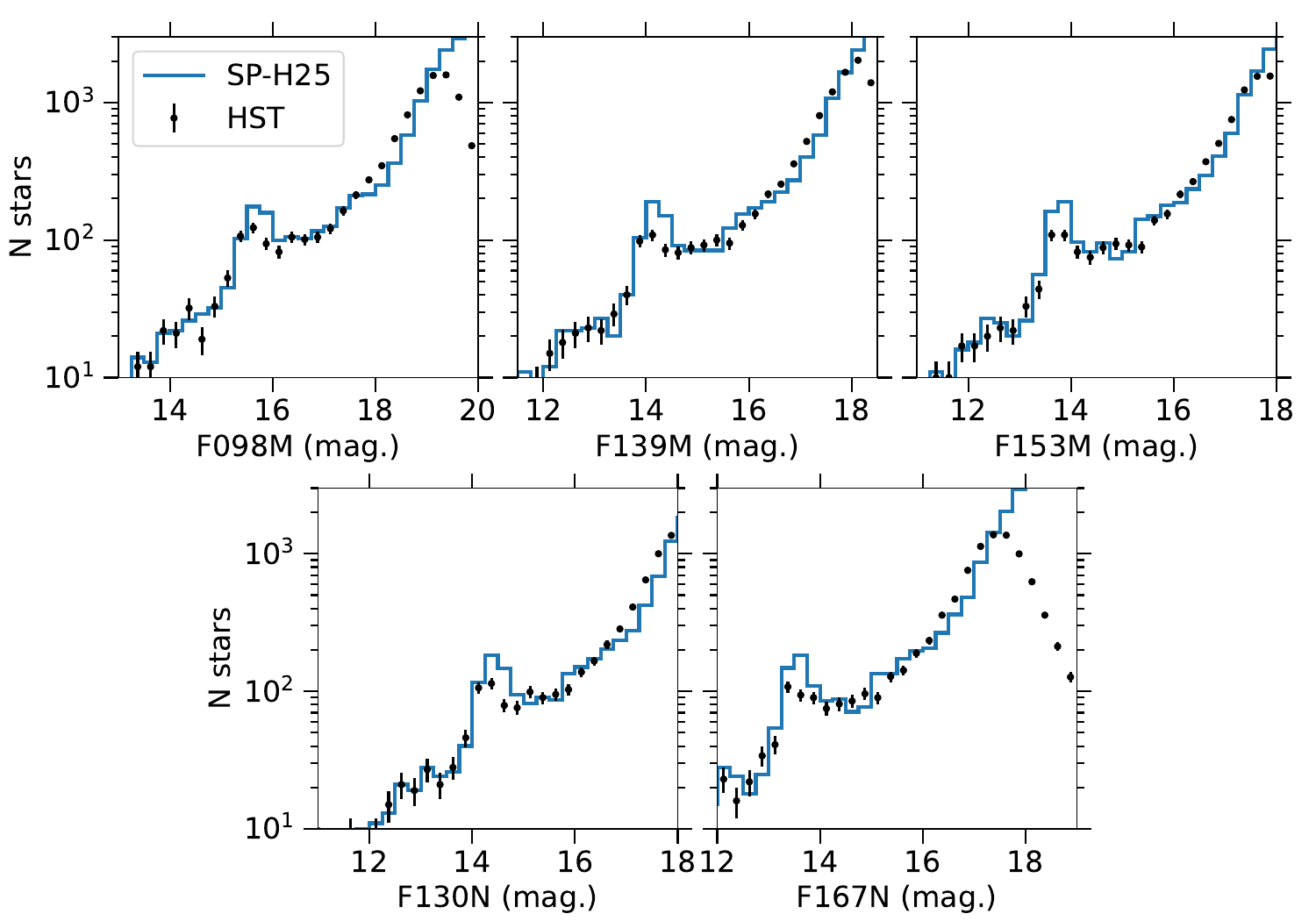}
    \caption{Model-data comparisons for the HST WFC3-IR data from \citet{Nataf2022,Nataf2025} in the \citetalias{Terry2026} HLSP for the HD138\_ACSWFC field at $(l,b) = (-0.49^\circ, -1.79^\circ$). Top row: color-magnitude diagrams for the observed (left) and simulated (right) catalogs. Middle row: medium-width filter luminosity functions for the observed (black) and simulated (blue) catalogs. Bottom row: narrow-width filter luminosity functions. Note: only stars with cross-matched optical counterparts from \citet{Terry2024} were included in the observational catalog.}
    \label{fig:hst_ir}
\end{figure}

Figure \ref{fig:hst_ir} shows color-magnitude diagrams and luminosity function comparisons for the cross-matched IR catalog in one subfield. An important caveat on any interpretation of these comparisons is that the sample provided in the \citetalias{Terry2026} HLSP includes only stars that were detected in optical imaging as well. Thus, it is biased against red stars. We compare them here to note CMD shapes and prominent features like the red clump rather than total star counts.

In the infrared LFs, we note an issue that was not obvious in the optical. The red clump star counts appear to be consistently overestimated by a up to a factor of nearly 2. When the full data set from this program becomes available, we will confirm whether this issue is consistent across the GBTDS fields. Because the issue is specific to stars in a small range of magnitudes, not a scaling issue for all star counts, the issue is likely relevant to stellar evolutionary factors rather than stellar density distributions. 
A modified initial mass function, metallicity distribution, or age may produce a different prevalence of red clump stars. 
A younger sub-population of Galactic bulge stars has been proposed in several observational studies \citep[e.g.,][]{Wang2025}, but other factors like helium enrichment may produce similar observational discrepancies \citep{Nataf2016}.

\end{document}